\documentclass[preprint,12pt,nopreprintline]{elsarticle}
\usepackage{lmodern,amssymb,amsmath}
\usepackage{microtype}
\usepackage[a4paper,hmargin=28mm,vmargin=27mm]{geometry}
\usepackage{url}
\usepackage{placeins}
\biboptions{sort&compress}
\usepackage[hidelinks]{hyperref}
\hypersetup{
  pdftitle={Repeat-pass interferometry for geosynchronous SAR: InSAR capability assessment of the LuTan-4 mission},
  pdfauthor={Ke Wang, Ruikang Zhai, Qingjun Zhang, Zhibin Wang, Jian Chen, Weirong Chen, Yuxiao Qin},
  pdfsubject={Author preprint},
  pdfkeywords={LuTan-4, Geosynchronous SAR, Repeat-pass interferometry, Orbital separation, Image coregistration}
}
\begin{document}
\begin{frontmatter}
\title{Repeat-pass interferometry for geosynchronous SAR:\\InSAR capability assessment of the LuTan-4 mission}
\author[1]{Ke Wang}
\author[1]{Ruikang Zhai}
\author[2]{Qingjun Zhang}
\author[2]{Zhibin Wang}
\author[1,3]{Jian Chen}
\author[3]{Weirong~Chen}
\author[1]{Yuxiao Qin\corref{cor1}}
\ead{yuxiao.qin@nwpu.edu.cn}
\cortext[cor1]{Corresponding author.}

\affiliation[1]{organization={School of Electronics and Information, Northwestern Polytechnical University},
addressline={1 Dongxiang Road, Chang'an District},city={Xi'an},postcode={710129},country={China}}
\affiliation[2]{organization={Department of Remote Sensing Satellite Systems, China Academy of Space Technology},
addressline={104 Youyi Road, Haidian District},city={Beijing},postcode={100094},country={China}}
\affiliation[3]{organization={China Centre for Resources Satellite Data and Application},
addressline={5 Fengxian East Road, Haidian District},city={Beijing},postcode={100094},country={China}}

\begin{abstract}
Launched by China in 2023, LuTan-4 (LT-4) is the world's first operational geosynchronous synthetic aperture radar (GEO SAR) satellite. Its nominal one-day repeat cycle and broad single-pass coverage provide new opportunities for high-frequency and wide-area surface deformation monitoring. However, non-parallel repeat-pass orbits complicate image coregistration and interferometric processing. This study combines two-line element (TLE) data with real SAR observations to systematically evaluate the LT-4 mission's repeat-pass interferometric capability. Over two months, the mean TLE-derived separation between successive passes ranged from 1.86 to 4.50~km across four orbital positions, well below the theoretical critical perpendicular baseline of 317--1087~km. We further develop a novel interferometric processing algorithm for GEO SAR. The algorithm combines robust affine modeling and iterative local residual correction to compensate for large and spatially varying offsets. Using LT-4 acquisitions over Datong and Shuozhou, China, we generate a series of wrapped interferograms, with one interferogram spanning approximately 200~km in range. Compared with conventional coregistration, the proposed algorithm for GEO SAR markedly improves interferometric coherence over the urban area and parts of the surrounding mountainous regions. In the mining area, the one-day LT-4 and 12-day Sentinel-1 interferograms show localized phase anomalies at the same three sites. Field surveys documented ground collapse and fissures at the site of the most pronounced LT-4 anomaly. These results demonstrate that LT-4 supports the systematic generation of interferograms across a wide range of temporal baselines and highlight the potential of one-day, wide-area observations for monitoring anomalous ground deformation.
\end{abstract}

\end{frontmatter}

\section{Introduction}
\label{sec1}

Interferometric Synthetic Aperture Radar (InSAR) provides all-day, all-weather, and high-precision Earth observation capabilities \cite{Bamler_1998, insar_review, Hanssen_2001} and has been widely used for topographic mapping \cite{TanDEM-X_dem, insar_dsm, Liao_2013_TopographicMapping}, surface deformation monitoring \cite{insar_deformation_measurement, Raucoules_2007_Subsidence, Ng_2017_MiningSubsidence}, and natural disaster monitoring \cite{Bovenga_2017_Landslide, insar_earthquake}. In recent years, China has successively launched several Low Earth Orbit (LEO) SAR satellites, including the GaoFen-3 (GF-3) \cite{GF3}, LuTan-1 (LT-1) \cite{LT1}, FuCheng-1 (FC-1) \cite{Han_2025_Fucheng1}, and ShenQi (SQ-1) \cite{Wen_2026_Fucheng_Shenqi}, substantially enhancing its Earth observation capability. However, conventional LEO InSAR is still subject to orbital revisit constraints and the common trade-off between swath width and spatial resolution, making it difficult to simultaneously achieve wide-area coverage, frequent temporal observations, and fine spatial resolution \cite{Zhang_InSAR_review_2025, GEO_SAR_Review_hu,
Li_GEOSAR_review_2025}. Geosynchronous SAR (GEO SAR) offers new opportunities for high-frequency, wide-area interferometric observations through its short revisit intervals and broad coverage. 

The concept of GEO SAR was first proposed by Tomiyasu in 1978 \cite{Tomiyasu_geosar_1978}, and its imaging capability from inclined geosynchronous orbits was further investigated in subsequent work \cite{Tomiyasu_geosar_1983}. Madsen et al. later investigated GEO SAR for tectonic mapping and disaster monitoring \cite{Madsen_GEOInSAR_2001,Madsen_GEOInSAR_2002}. Subsequent mission concepts included the Global Earthquake Satellite System (GESS) \cite{GESS_2003} and GeoSTARe for quasi-continuous regional observation \cite{MontiGuarnieri_GeoSTARe_2016}, with applications extending to solid Earth and water-cycle science \cite{geosar_water_cycle}. In China, GEO SAR research has expanded from SAR imaging algorithms \cite{Hu_geosar_2013, Wu_BP_2023, Ding_image_2022} and system parameter design \cite{Ding_parameter_2016} to orbital perturbations and atmospheric effects \cite{Kou_orbit_2011, Jiang_orbit_2015, Dong_orbit_2016, Hu_ionosphere_2016, Dong_troposphere_2019}, repeat-pass interferometry \cite{Hu_geosar_insar_2015}, and elevation and three-dimensional deformation retrieval \cite{Hu_deformation_2017, Li_multibaseline_InSAR_2022}. Much of this work relied on theoretical analysis and simulations \cite{GEO_SAR_Review_hu, Li_GEOSAR_review_2025}. Few studies have compared interferograms generated from spaceborne GEO SAR single-look complex (SLC) data across different temporal baselines and surface types.

In 2023, China successfully launched LuTan-4 (LT-4) \cite{Zhang_LT4_2025}, the world's first operational GEO SAR satellite. With its nominal one-day repeat cycle, 500--1000~km swath width, and long observation duration, LT-4 provides new opportunities for high-frequency and wide-area InSAR observations \cite{Zhang_LT4_2025, Li_GEOSAR_review_2025}. By early 2026, LT-4 had completed joint in-orbit testing and entered the operational phase \cite{CAST_LT4_service}.

The imaging geometry and signal characteristics of GEO SAR differ substantially from those of LEO SAR, making conventional LEO SAR imaging and InSAR methods difficult to apply directly \cite{Hu_geosar_insar_2015, Liu_focusing_image_2025}. The high orbital altitude and orbital perturbations of GEO SAR can produce relatively large spatial baselines between repeat-pass acquisitions \cite{Monti_2025, Hu_geosar_insar_2015}. In addition, the nonparallel repeat-pass geometry introduces spatially varying offsets between the master and slave images \cite{Chen_geometric_decorrelation_2022, Hu_geosar_insar_2015}. In conventional InSAR coregistration, cross-correlation relies on image similarity, whereas geometric approaches depend on the accuracy of the orbit information and digital elevation model (DEM) \cite{Sansosti_geometric_registration_2006, Qin_coregistration_2018}. Pronounced geometric differences challenge patch matching and limit the ability of conventional low-order offset models to represent spatially varying distortions \cite{Qin_coregistration_2018, Chen_bigdistortion_coregistration_2016}.

Based on orbit information derived from two-line element (TLE) data and multi-temporal LT-4 SLC data, this study evaluates the repeat-pass interferometric capability of the LT-4 mission. The main contributions are as follows.

\begin{itemize}
    \item We systematically assess the suitability of the LT-4 orbit for repeat-pass interferometry. Using two months of TLE data, we quantify the separation between successive passes and the cumulative drift at four orbital positions. We compare the estimated separations with the critical perpendicular baseline and examine how the height of ambiguity varies with incidence angle and perpendicular baseline.

    \item We develop a new GEO InSAR algorithm for nonparallel repeat passes. After fitting a robust scene-scale affine model, the algorithm iteratively refines a local offset field using residual offsets measured after each resampling of the original slave image. Using LT-4 acquisitions, we generate a series of interferograms at different temporal baselines and qualitatively assess coherence and fringe patterns over urban, mountainous, and mining areas. For the one-day pair, the proposed algorithm appears to improve coherence over the urban area and parts of the surrounding mountains relative to conventional coregistration.

    \item We demonstrate the potential of one-day LT-4 observations for monitoring anomalous ground deformation in mining areas. Localized phase anomalies in the one-day LT-4 interferogram coincide spatially with those in a 12-day Sentinel-1 (S-1) interferogram at three sites. Field surveys documented ground collapse and fissures at the site of the most pronounced LT-4 anomaly.
\end{itemize}

The remainder of this paper is organized as follows. Section 2 introduces the theoretical background, orbital geometry, and coregistration and interferometric processing methods for GEO InSAR. Section 3 describes the study area and datasets, and presents the TLE-based interferometric capability assessment and the resulting GEO SAR interferograms. Section 4 compares TLE-derived orbit estimates with the orbit information provided in the SAR metadata, and evaluates coregistration performance. Section 5 concludes the study.

\section{Materials and methods}
\subsection{Range spectral overlap and height sensitivity}

Repeat-pass InSAR exploits the phase difference between complex SAR images acquired over the same ground area at different times to measure topographic elevation or surface deformation \cite{Hanssen_2001, Bamler_1998}. Temporal and geometric decorrelation are two major factors limiting its performance \cite{Zebker_1992, Bamler_1998, Hanssen_2001}. Compared with conventional LEO SAR missions, GEO SAR can provide shorter revisit intervals. For short temporal baselines, temporal decorrelation caused by changes in surface scattering properties can be limited. However, baseline-induced geometric decorrelation remains a key concern for GEO InSAR. Orbital perturbations and drift in inclined geosynchronous orbits can cause substantial spatial separation between repeat-pass acquisitions \cite{Dong_orbit_2016}. Even acquisitions separated by short time intervals may have large spatial baselines. The distinct observation geometry of GEO SAR also leads to differences in flat-Earth phase distribution and topographic phase sensitivity compared with LEO SAR. Therefore, it is important to characterize spatial baseline variations and determine the critical baseline to assess the feasibility of repeat-pass GEO SAR interferometry.

\begin{figure}[!htbp]
    \centering
    \begin{minipage}[b]{0.47\textwidth}
\centering
\includegraphics[width=0.90\textwidth]{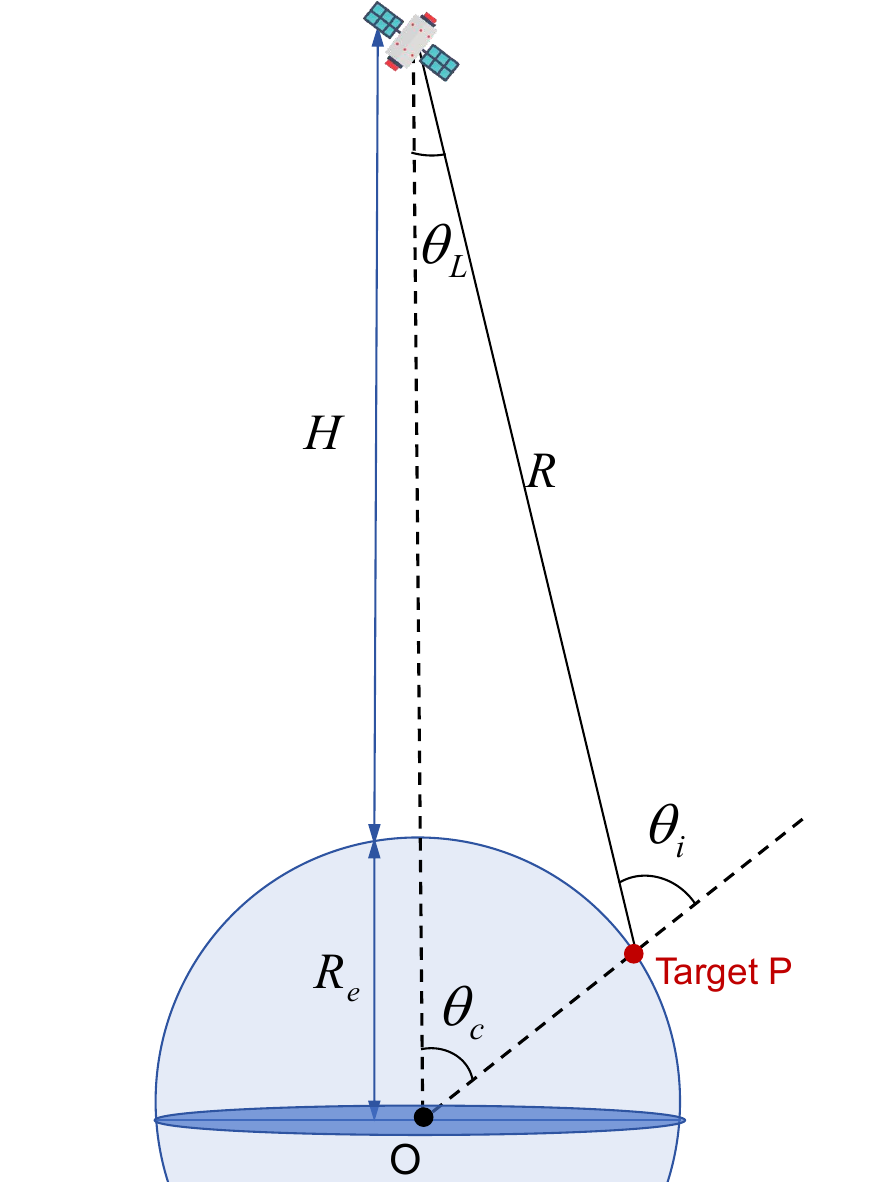}
\par\smallskip (a)
\end{minipage}
\hfill
\begin{minipage}[b]{0.47\textwidth}
\centering
\includegraphics[width=0.90\textwidth]{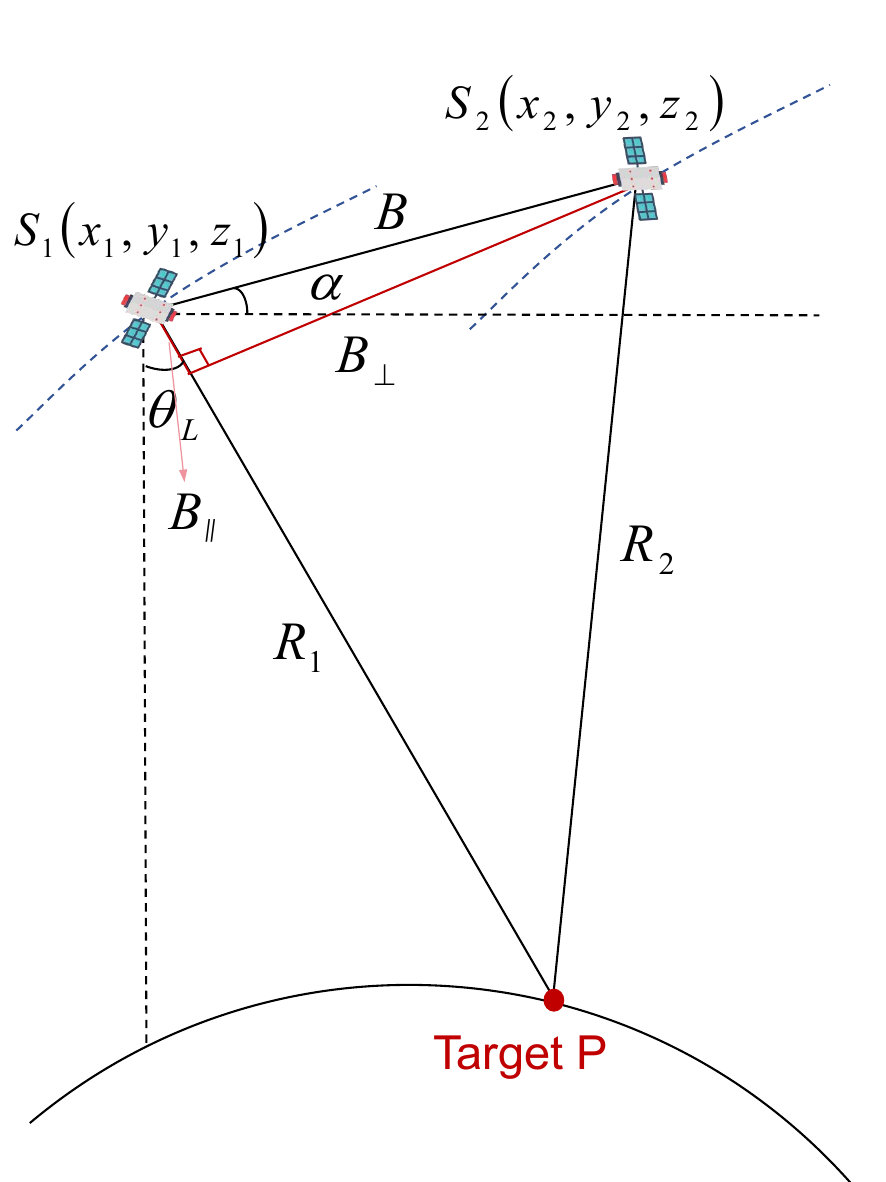}
\par\smallskip (b)
\end{minipage}

    \caption{GEO InSAR observation and baseline geometry.
    (a)
    Spherical-Earth observation geometry relating orbital altitude, Earth radius, slant range, look angle, incidence angle, and geocentric angle.
    (b)
    Local range-plane representation of the repeat-pass baseline under the small-squint approximation. The baseline components parallel and perpendicular to the radar line of sight are denoted by $B_\parallel$ and $B_\perp$, respectively.}
    \label{fig:geo_insar_geometry}
\end{figure}

The spatial baseline affects GEO InSAR through both range geometric decorrelation and topographic phase sensitivity. Under a local interferometric approximation, increasing the magnitude of the perpendicular baseline increases the range spectral shift and reduces the common spectral bandwidth \cite{Bamler_1998, Hanssen_2001}. It also increases topographic phase sensitivity when the wavelength, slant range, and incidence angle are fixed. For wide-swath GEO SAR observations, these effects must be evaluated using the local slant range and incidence angle. This section therefore adopts spherical-Earth observation geometry to calculate the slant range. The critical perpendicular baseline \(B_{\perp,\mathrm{crit}}\) and height of ambiguity \(h_{2\pi}\) are then evaluated under the local approximation to quantify the range geometric decorrelation constraint and topographic phase sensitivity, respectively.

To establish the observation geometry required for the baseline analysis, Earth curvature is considered in deriving the relationship among orbital altitude, slant range, and incidence angle \cite{Sheng_EarthCurvature_2011}, as illustrated in Figure~\ref{fig:geo_insar_geometry}(a). Let $\mathbf p$ denote a ground target on the reference surface, and let $t_1(\mathbf p)$ denote its acquisition time in the master image. The reference Earth radius is denoted by $R_e$, and the satellite altitude at $t_1(\mathbf p)$ is denoted by $H[t_1(\mathbf p)]$. The look angle $\theta_L$ is defined at the satellite as the angle between the line of sight (LOS) and the nadir direction, whereas the incidence angle $\theta_i$ is defined at the ground target as the angle between the target-to-satellite direction and the local outward normal. Let $\theta_c$ denote the geocentric angle between the radial directions of the satellite and the ground target. The three angles then satisfy
\begin{equation}
    \theta_i(\mathbf p)=\theta_L(\mathbf p)+\theta_c(\mathbf p).
    \label{eq:look_incidence_relation}
\end{equation}
The corresponding slant range is given by
\begin{equation}
    R(\mathbf p)=
    \sqrt{\left\{R_e+H[t_1(\mathbf p)]\right\}^2
    -R_e^2\sin^2\theta_i(\mathbf p)}
    -R_e\cos\theta_i(\mathbf p).
    \label{eq:geo_slant_range}
\end{equation}
Equation~\eqref{eq:geo_slant_range} provides the slant range used in the subsequent derivation of the critical perpendicular baseline and height of ambiguity.

As illustrated in Figure~\ref{fig:geo_insar_geometry}(b), the spatial baseline $\mathbf B(\mathbf p)$ is the vector from the master satellite position $S_1$ to the slave satellite position $S_2$ in a common Earth-fixed coordinate system. These positions correspond to the acquisition times $t_1(\mathbf p)$ and $t_2(\mathbf p)$, respectively. The corresponding slant ranges to target $\mathbf p$ are denoted by $R_1(\mathbf p)$ and $R_2(\mathbf p)$. In this study, only baseline-induced range geometric decorrelation is considered. Under the local small-squint approximation, the baseline components relevant to the range geometry can therefore be analyzed in the local range plane. Within this plane, the baseline components parallel and perpendicular to the radar LOS are given by
\begin{equation}
    B_{\parallel}
    =\mathbf B\cdot\hat{\mathbf e}_{\mathrm{LOS}},
    \qquad
    B_{\perp}
    =\mathbf B\cdot\hat{\mathbf e}_{\perp},
    \label{eq:baseline_los_components}
\end{equation}
where $\hat{\mathbf e}_{\mathrm{LOS}}$ and $\hat{\mathbf e}_{\perp}$ denote the local unit vectors parallel and perpendicular to the LOS within the range plane, respectively. The perpendicular baseline $B_\perp$ governs the range spectral shift and the associated geometric decorrelation, and also determines the topographic phase sensitivity.

Range geometric decorrelation results from the relative shift between the range spectra of the two acquisitions caused by their different viewing geometries. Assuming a locally horizontal surface, a small angular separation between the two observations, and a common rectangular range bandwidth $W_r$, the range spectral shift can be approximated as \cite{Hanssen_2001}
\begin{equation}
    |\Delta f_r(\mathbf p)|
    \approx
    \frac{c|B_\perp(\mathbf p)|}
    {\lambda R(\mathbf p)\tan\theta_i(\mathbf p)},
    \label{eq:range_spectral_shift}
\end{equation}
where $c$ is the speed of light. The critical perpendicular baseline is reached when the range spectral shift equals the processed range bandwidth, such that the common range spectral bandwidth vanishes, i.e., $|\Delta f_r|=W_r$ \cite{Bamler_1998, Hanssen_2001}. Therefore,
\begin{equation}
    \begin{aligned}
    B_{\perp,\mathrm{crit}}(\mathbf p)
    &=
    \frac{\lambda W_r R(\mathbf p)\tan\theta_i(\mathbf p)}{c} \\
    &=
    \frac{\lambda [{\sqrt{\left\{R_e+H[t_1(\mathbf p)]\right\}^2
    -R_e^2\sin^2\theta_i(\mathbf p)}
    -R_e\cos\theta_i(\mathbf p)}]\tan\theta_i(\mathbf p)}{2\rho_r},
    \end{aligned}
    \label{eq:critical_perpendicular_baseline}
\end{equation}
where $\rho_r=c/(2W_r)$ is the ideal slant-range resolution for the assumed rectangular bandwidth \cite{Hanssen_2001, Bamler_1998}. Here, the slant range $R(\mathbf p)$ is evaluated using Equation~\eqref{eq:geo_slant_range}. Therefore, $B_{\perp,\mathrm{crit}}$ varies with the local slant range and incidence angle.

Under the same rectangular spectrum assumption and without common band range filtering, the corresponding range geometric
coherence is given by \cite{Bamler_1998}
\begin{equation}
    \gamma_B(\mathbf p)
    =\max\left\{0,\,1-\frac{|B_\perp(\mathbf p)|}
    {B_{\perp,\mathrm{crit}}(\mathbf p)}
    \right\}.
    \label{eq:baseline_coherence}
\end{equation}
Previous repeat-track studies have indicated that interferometry over flat terrain can remain effective for track separations on the order of one-tenth of the critical perpendicular baseline \cite{Hensley_2005_UAVSAR}. Following this empirical reference scale, approximately 10\% of the critical perpendicular baseline is adopted as a reference for limited range geometric decorrelation. Under the ideal rectangular spectrum model, this corresponds to approximately 90\% common range spectral overlap. This reference applies to range spectral overlap. Other sources of decorrelation can reduce the observed coherence.

In addition to causing range geometric decorrelation, the perpendicular baseline also controls the sensitivity of the interferometric phase to topographic elevation. Under the same local approximation, the topographic phase sensitivity can be approximated as
\begin{equation}
    \left|\frac{\partial\phi_{\mathrm{topo}}(\mathbf p)}{\partial h}\right|\approx\frac{4\pi|B_\perp(\mathbf p)|}{\lambda [{\sqrt{\left\{R_e+H[t_1(\mathbf p)]\right\}^2
    -R_e^2\sin^2\theta_i(\mathbf p)}
    -R_e\cos\theta_i(\mathbf p)}]\sin\theta_i(\mathbf p)}.
    \label{eq:height_sensitivity}
\end{equation}
The height of ambiguity $h_{2\pi}$, defined as the elevation change corresponding to a $2\pi$ topographic phase variation, is given by
\begin{equation}
    h_{2\pi}(\mathbf p)=\frac{\lambda [{\sqrt{\left\{R_e+H[t_1(\mathbf p)]\right\}^2
    -R_e^2\sin^2\theta_i(\mathbf p)}
    -R_e\cos\theta_i(\mathbf p)}]\sin\theta_i(\mathbf p)}{2|B_\perp(\mathbf p)|}.
    \label{eq:height_ambiguity}
\end{equation}
For fixed wavelength, slant range, and incidence angle, increasing $|B_\perp|$ decreases $h_{2\pi}$ and therefore increases the topographic phase sensitivity. Conversely, a smaller perpendicular baseline increases $h_{2\pi}$ and reduces the residual topographic phase caused by a given elevation error.

The critical perpendicular baseline $B_{\perp,\mathrm{crit}}$ characterizes the baseline constraint associated with range geometric decorrelation, whereas the height of ambiguity $h_{2\pi}$ characterizes the topographic phase sensitivity. Together, these two quantities are used to evaluate the baseline-related interferometric geometry of GEO SAR repeat-pass observations.

\subsection{GEO SAR orbital geometry}

\begin{figure}[htbp!]
    \centering
    \includegraphics[width=0.95\textwidth]{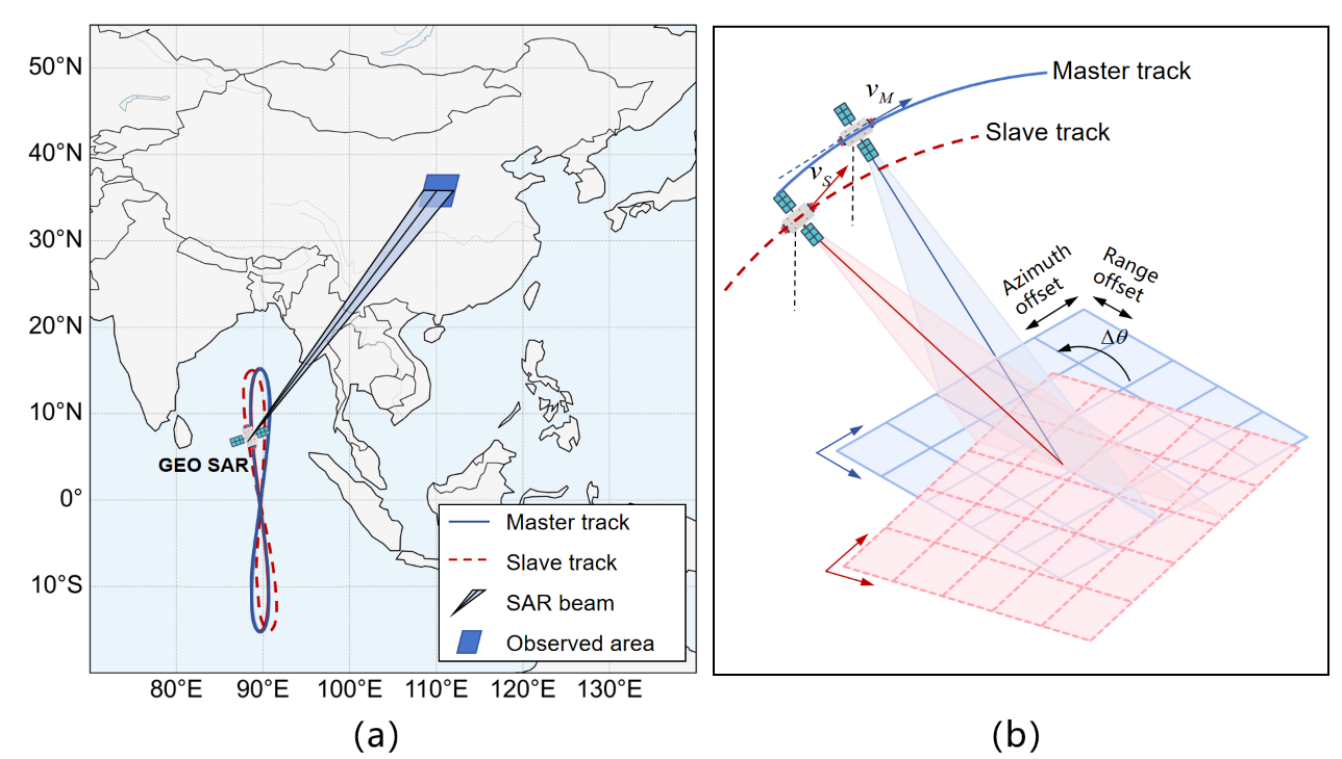}
    \caption{Repeat-pass orbital and imaging geometry of GEO SAR. (a) Figure-eight ground tracks and observed area. (b) Nonparallel repeat-pass geometry and the resulting range and azimuth offsets, together with the relative rotation $\Delta\theta$, between the master and slave images. }
    \label{fig:geo_orbital_geometry}
\end{figure}

GEO SAR exhibits nonparallel repeat-pass trajectories, which can lead to a nonlinear mapping between master and slave image coordinates. GEO SAR satellites operating in inclined geosynchronous orbits observe the Earth from an altitude of approximately 36,000 km. Unlike a geostationary platform, the satellite moves relative to the ground and traces a characteristic figure-eight ground track for the orbital configuration considered here \cite{Bruno_2006}. Figure~\ref{fig:geo_orbital_geometry}(a) illustrates the repeat-pass ground tracks and the observed area. The high orbital altitude results in a long slant range, while the long observation duration causes the satellite position and local motion direction to vary continuously during the observation period.

Orbital perturbations and drift cause temporal variations in the GEO SAR orbital state \cite{Dong_orbit_2016}. Consequently, the repeat-pass trajectories can differ in both position and local direction, resulting in nonparallel repeat-pass geometry \cite{Hu_geosar_insar_2015}. As illustrated in Figure~\ref{fig:geo_orbital_geometry}(b), the corresponding satellite velocity vectors, $\mathbf{v}_M$ and $\mathbf{v}_S$, may differ in direction, resulting in different local viewing geometries and radar LOS.

These geometric differences alter the mapping of the same ground scene into the range and azimuth coordinates of the two SAR images. Differences in slant range primarily affect the range coordinates, whereas differences in target observation time and Doppler geometry primarily affect the azimuth coordinates. As a result, the relative offsets between the master and slave images can vary spatially across the scene. The resulting geometric differences may include range and azimuth offsets as well as a relative rotation $\Delta\theta$ \cite{Hu_geosar_insar_2015, Chen_geometric_decorrelation_2022}, as schematically illustrated in Figure~\ref{fig:geo_orbital_geometry}(b). Here, $\Delta\theta$ denotes the relative rotation between the master and slave image coordinate grids. Across a wide imaging scene, spatial variations in viewing geometry can lead to a nonlinear mapping between master and slave image coordinates. Therefore, a single translation is generally insufficient to align the master and slave images. Accurate coregistration requires a geometric mapping that accommodates spatially varying offsets. Such a mapping should establish correspondence between image samples associated with the same ground location.

\subsection{Coregistration of GEO SAR images}

In repeat-pass GEO SAR with non-parallel tracks, the offset field between the master and slave SLC images cannot generally be represented by a single linear or low-order polynomial model. Instead, it varies irregularly across azimuth and range and exhibits local variation associated with topographic relief. A single global transformation therefore cannot capture this nonlinear mapping with the stringent subpixel accuracy required for interferometry. We therefore propose a coregistration framework that decomposes the offset field into a robust scene-scale affine component and a locally adaptive residual lookup table (LUT).

\begin{figure}[!t]
    \centering
    \includegraphics[width=1.0\textwidth]{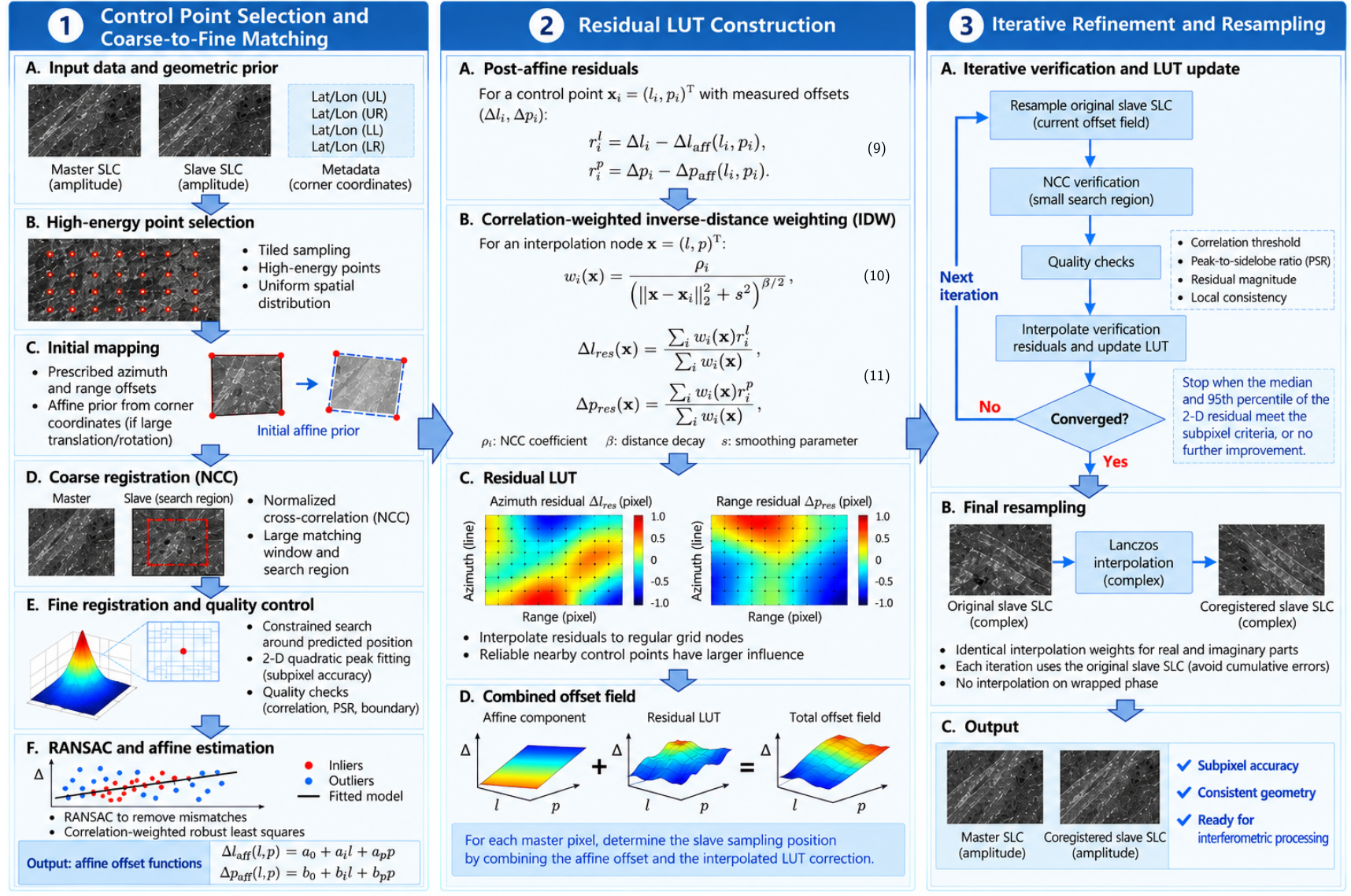}
    \caption{Coregistration of LT-4 image pairs. Master and slave SLC images are first co-registered through affine estimation from screened control points. Local residual offsets are then refined by iterative verification and residual-LUT updates before the original slave SLC is resampled onto the master grid.}
    \label{fig:coreg_workflow}
\end{figure}

Spatially distributed high-energy points are first selected from the master amplitude image using a tiled sampling scheme (Figure~\ref{fig:coreg_workflow}). Their approximate locations in the slave image are predicted from prescribed azimuth and range offsets. For image pairs with large translations or rotations, an affine prior derived from the geolocation coordinates of the four image corners in the product metadata is also used. Coarse registration is performed by normalized cross-correlation (NCC) of the image magnitudes using relatively large matching windows and search regions \cite{Li_InSAR_Coreg_2012}. The coarse mapping then constrains fine NCC matching around each predicted slave position, and a two-dimensional quadratic surface fitted around the correlation peak refines the offsets to subpixel precision \cite{Pallotta_Coreg_2020}. Matches with low correlation, a low peak-to-sidelobe ratio (PSR), or a peak near the search boundary are discarded. Random sample consensus (RANSAC) \cite{Fischler_RANSAC_1981} removes the remaining gross mismatches, after which a correlation-weighted robust least-squares fit estimates the affine offset functions. The resulting affine offsets are $\Delta l_{\mathrm{aff}}(l,p)=a_0+a_l l+a_p p$ and $\Delta p_{\mathrm{aff}}(l,p)=b_0+b_l l+b_p p$, where $l$ and $p$ denote the azimuth and range coordinates on the master grid, respectively.

The affine model provides a stable scene-scale mapping but cannot account for all local nonlinear offsets. For an accepted control point at $\mathbf{x}_i=(l_i,p_i)^{\mathrm{T}}$, let $(\Delta l_i,\Delta p_i)$ denote the measured master-to-slave offsets. The post-affine residuals are defined as
\begin{equation}
\begin{aligned}
 r_i^l &= \Delta l_i-\Delta l_{\mathrm{aff}}(l_i,p_i),\\
 r_i^p &= \Delta p_i-\Delta p_{\mathrm{aff}}(l_i,p_i).
\end{aligned}
\label{eq:post_affine_residuals}
\end{equation}

These residuals are interpolated at regular LUT nodes using correlation-weighted inverse-distance weighting (IDW). For an interpolation node $\mathbf{x}=(l,p)^{\mathrm{T}}$, the weight assigned to the $i$th control point is
\begin{equation}
 w_i(\mathbf{x})=
 \frac{\rho_i}
 {\left(\left\lVert\mathbf{x}-\mathbf{x}_i\right\rVert_2^2+s^2\right)^{\beta/2}},
\label{eq:idw_weight}
\end{equation}
and the residual corrections are calculated as
\begin{equation}
\begin{aligned}
 \Delta l_{\mathrm{res}}(\mathbf{x})
 &=
 \frac{\sum_i w_i(\mathbf{x})r_i^l}
 {\sum_i w_i(\mathbf{x})},\\
 \Delta p_{\mathrm{res}}(\mathbf{x})
 &=
 \frac{\sum_i w_i(\mathbf{x})r_i^p}
 {\sum_i w_i(\mathbf{x})}.
\end{aligned}
\label{eq:residual_lut_interpolation}
\end{equation}
Here, $\rho_i$ is the NCC coefficient of the control point, $\beta$ controls the distance decay, and $s$ is a smoothing parameter. The summations are taken over the accepted control points within the interpolation neighborhood. This weighting gives greater influence to reliable nearby matches while retaining the affine model as the global geometric constraint.

At each pixel on the master grid, the affine offset is combined with a bilinearly interpolated LUT correction to determine the corresponding sampling position in the slave image. The residual LUT is further refined through a closed-loop procedure. At each iteration, the current offset field is used to resample the original complex slave SLC onto the master grid. A small-search NCC check is then performed between the master amplitude and the resampled slave amplitude. Verification matches are retained only if they satisfy the prescribed criteria for correlation, PSR, residual magnitude, and local consistency. Their residual offsets are interpolated into a correction field and accumulated in the LUT. Iteration stops when the median and 95th percentile of the two-dimensional verification residual meet the prescribed subpixel thresholds, or when further updates no longer improve the solution.

After convergence, the original slave SLC is resampled using the final offset field and Lanczos interpolation. Identical interpolation weights are applied to the real and imaginary components rather than directly to the wrapped phase. Each iteration starts from the original slave SLC instead of the preceding resampled image, thereby avoiding cumulative interpolation degradation. The output is a complex slave SLC coregistered to the master grid.

\subsection{GEO InSAR processing}

\begin{figure}[!htbp]
    \centering
    \includegraphics[width=0.95\textwidth]{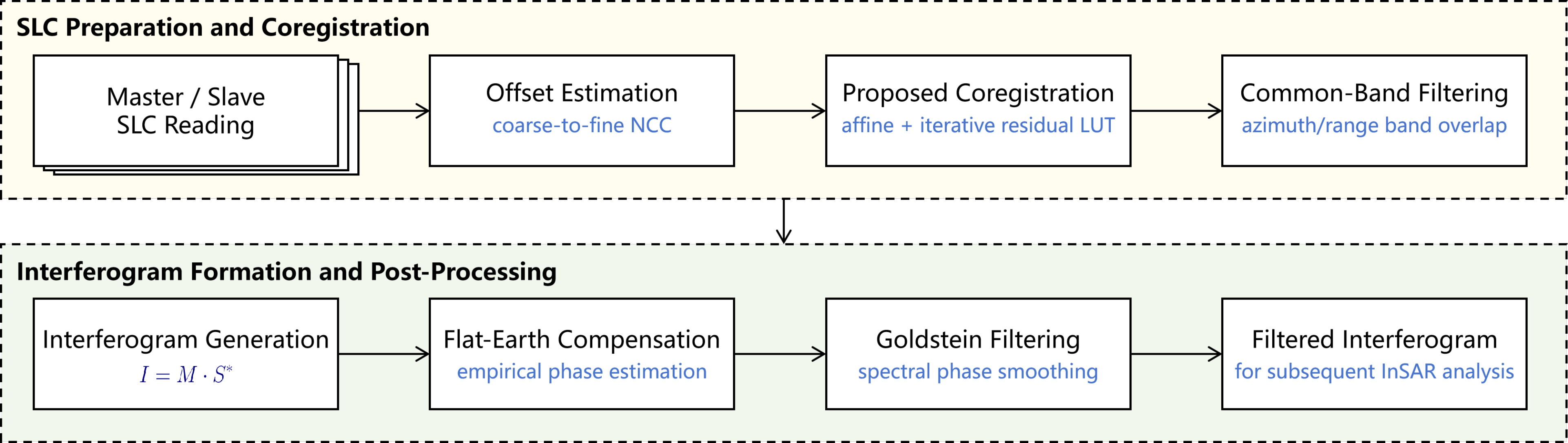}
    \caption{Workflow of GEO InSAR processing, including SLC reading, coarse-to-fine offset estimation, affine and local offset correction, common-band filtering, interferogram formation, flat-Earth phase compensation, and Goldstein filtering.}
    \label{fig:InSAR_processing_workflow}
\end{figure}

Figure~\ref{fig:InSAR_processing_workflow} outlines the processing sequence. The master and slave SLC products are read with the metadata defining their image dimensions, sampling geometry, and valid coverage. The slave SLC is resampled onto the master grid using the coregistration method described in Section~2.3. All subsequent processing is restricted to the common valid area of the two images.

Common-band filtering is performed in both azimuth and range to reduce spectral decorrelation caused by differences in Doppler centroid and range-frequency support between the two acquisitions. The overlapping spectral intervals are identified, and only the spectral components shared by the master and slave SLCs are retained. The common-band-filtered SLC pair is then used to form the complex interferogram.

After empirical flat-Earth phase compensation, any significant residual linear phase ramp is estimated in azimuth and range and removed. The corrected interferogram is multilooked by averaging complex samples over azimuth and range windows. Adaptive Goldstein filtering is then applied to overlapping patches in the two-dimensional frequency domain. We retain the topographic phase for the comparison across surface types and repeat intervals. For the separate mining-area comparison with S-1, we also remove the modeled topographic phase. Both products are wrapped interferograms.

\section{Results}
\subsection{Study area and datasets}
\begin{figure}[!htbp]
    \centering
    \begin{minipage}[b]{0.90\textwidth}
\centering
        \includegraphics[width=\textwidth]{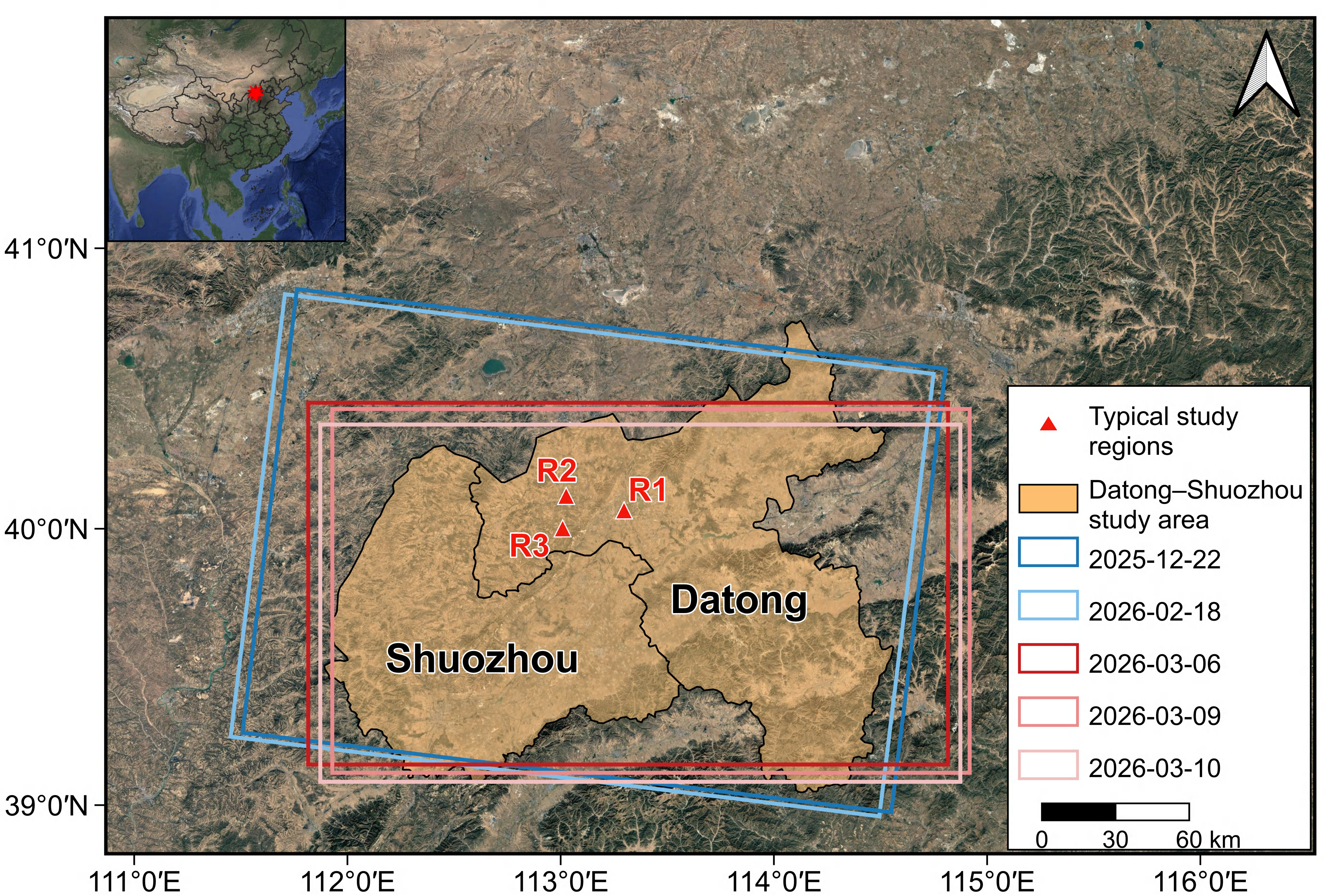}
\par\smallskip (a)
\end{minipage}
\par\medskip
\begin{minipage}[b]{0.28\textwidth}
\centering
        \includegraphics[width=\textwidth]{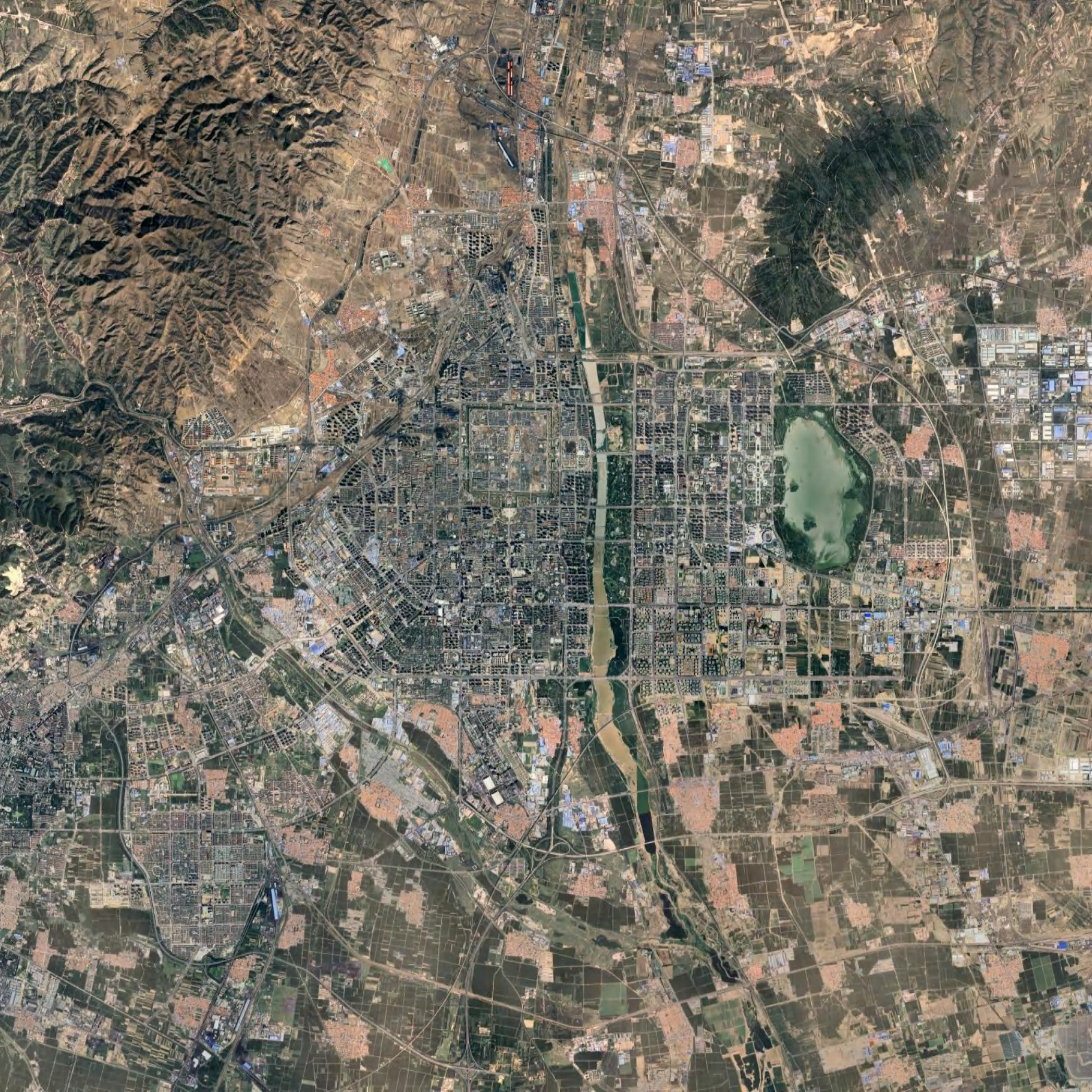}
\par\smallskip (b)
\end{minipage}
\hfill
\begin{minipage}[b]{0.28\textwidth}
\centering
        \includegraphics[width=\textwidth]{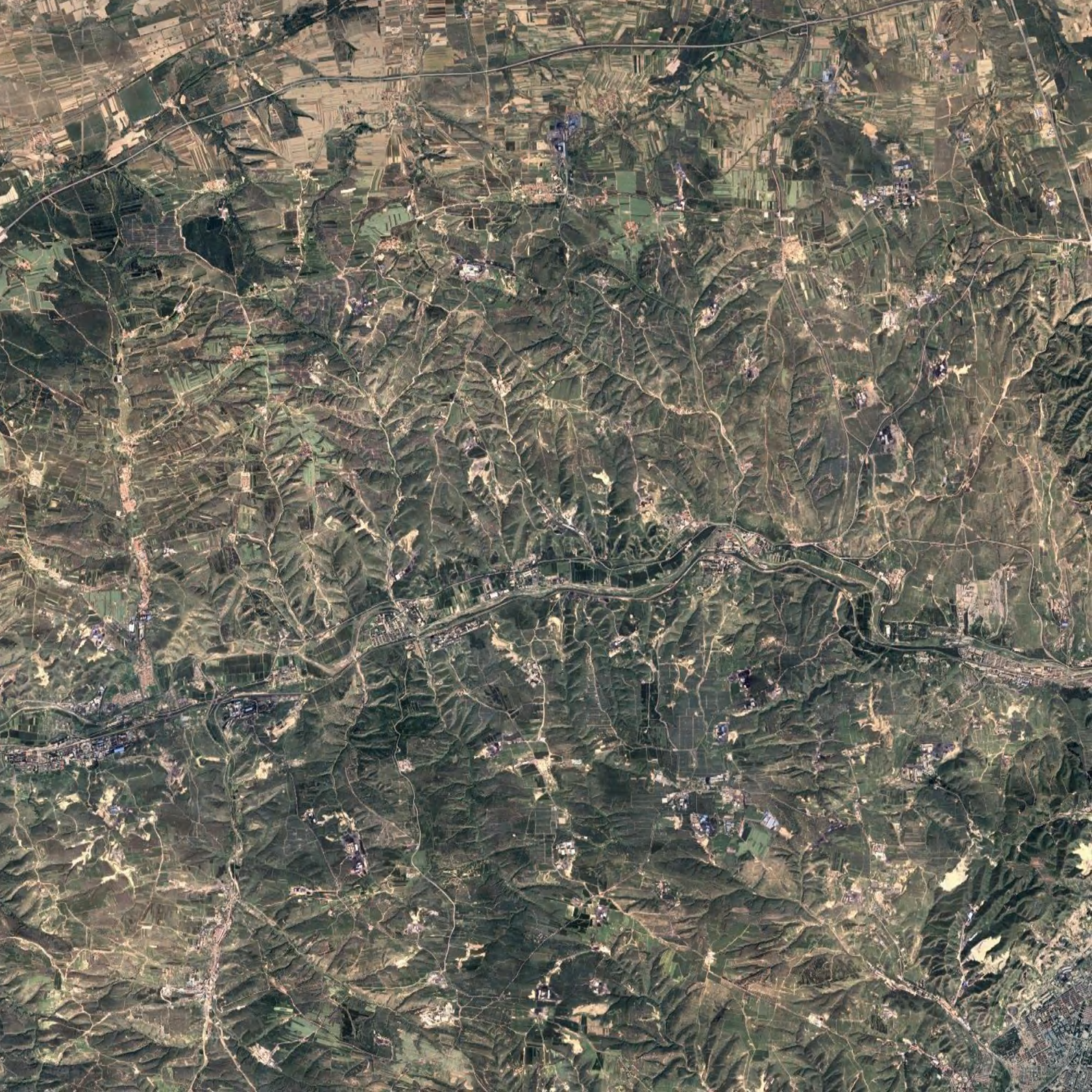}
\par\smallskip (c)
\end{minipage}
\hfill
\begin{minipage}[b]{0.28\textwidth}
\centering
        \includegraphics[width=\textwidth]{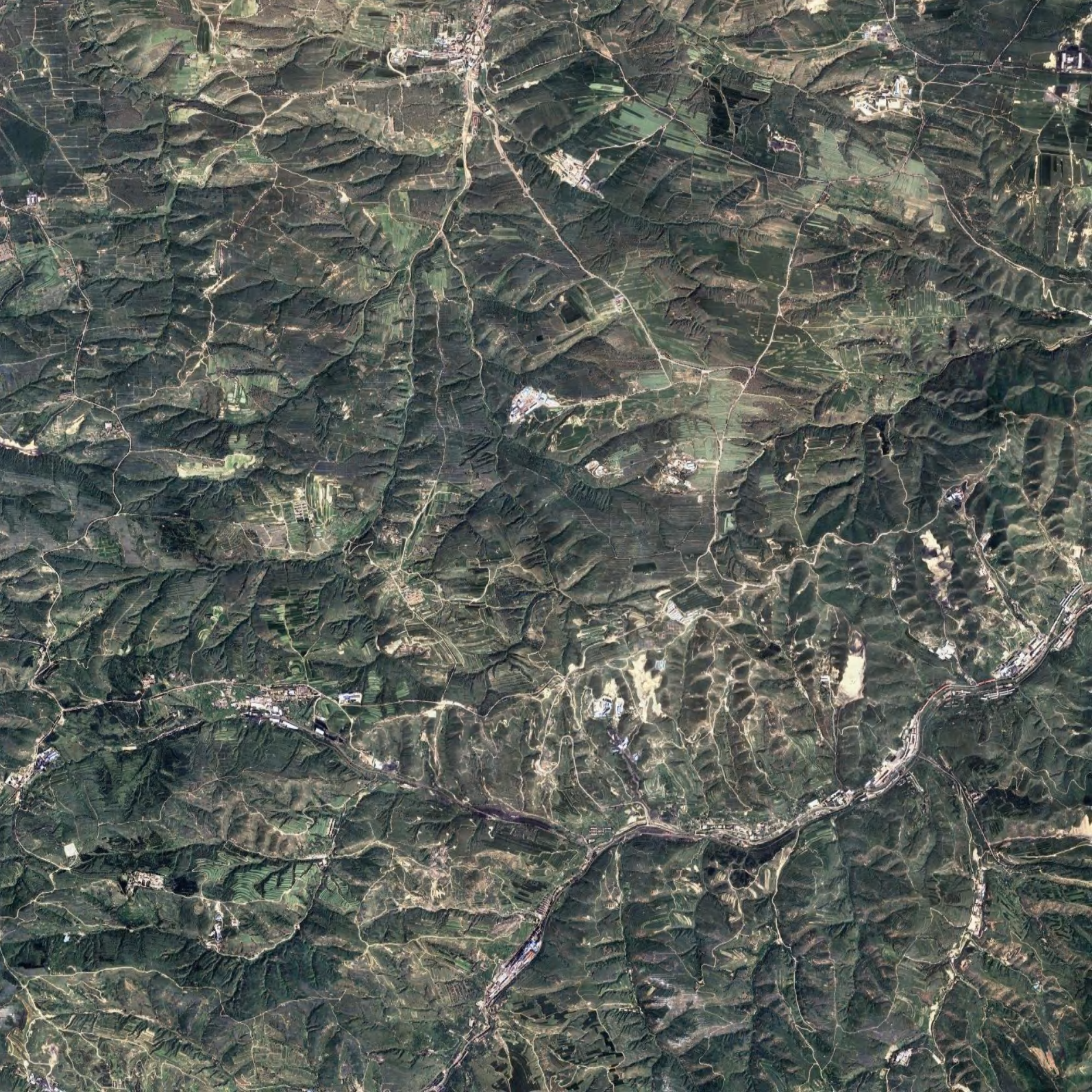}
\par\smallskip (d)
\end{minipage}

    \caption{Study area and representative subregions.
    (a) Datong--Shuozhou study area, spatial coverage of the five LT-4 SLC images, and locations of R1--R3.
    (b) Urban area R1.
    (c) Mountainous area R2.
    (d) Mining area R3.}
    \label{fig:aoi}
\end{figure}

Previous studies have used Chinese SAR satellite data, including LT-1 and FC-1 observations, for interferometric measurements and mining subsidence monitoring in the Datong region \cite{Ji_LT1_2023, Hu_LT1_Datong_2024, Tang_FC1_Datong_2026}. The study area is located in northern Shanxi Province, China, and covers parts of Datong and Shuozhou. It extends from approximately $111.46^\circ\mathrm{E}$ to $114.85^\circ\mathrm{E}$ and from $39.04^\circ\mathrm{N}$ to $40.61^\circ\mathrm{N}$, as shown in Figure~\ref{fig:aoi}(a). The study area lies along the northeastern margin of the Loess Plateau, where the Datong Basin transitions into the surrounding mountainous terrain. Basins, hills, and mountainous terrain are distributed across the study area, resulting in pronounced variations in topography and land cover. The Datong--Shuozhou region is rich in coal resources, and long-term mining activities have induced localized surface deformation, including land subsidence, ground fissures, and ground collapse \cite{Ji_LT1_2023, Xu_Datong_2022, Hu_LT1_Datong_2024}. This study selects three representative subregions, R1--R3, to represent different surface conditions, corresponding to an urban area, a mountainous area, and a mining area, respectively. Their locations are shown in Figure~\ref{fig:aoi}(b)--(d). These subregions differ considerably in surface scattering characteristics and topographic conditions, providing representative scenes for evaluating the practical interferometric performance of GEO SAR under diverse surface conditions.

\begin{table}[htbp]
    \centering
    \caption{Interferometric pairs and acquisition parameters
    for the Datong--Shuozhou comparison. Dates are listed chronologically.}
    \label{tab:sar_datasets}
    \small
    \setlength{\tabcolsep}{4.2pt}
    \begin{tabular}{ccccccc}
        \hline
        Satellite & Earlier date & Later date
        & $\Delta t$ (d) & Mode & Polarization & Orbit \\
        \hline
        LT-4 & 2026-03-09 & 2026-03-10 & 1
             & STRIP1 & HH & Ascending \\
        LT-4 & 2026-03-06 & 2026-03-09 & 3
             & STRIP1 & HH & Ascending \\
        LT-4 & 2025-12-22 & 2026-02-18 & 58
             & STRIP1 & HH & Ascending \\
        \hline
        S-1  & 2026-03-03 & 2026-03-15 & 12
             & IW & VV & Ascending \\
        \hline
    \end{tabular}
\end{table}

The Datong--Shuozhou comparison uses five LT-4 SLC images. The acquisition dates, imaging parameters, and interferometric pairs are summarized in Table~\ref{tab:sar_datasets}. All images were acquired in STRIP1 mode with HH polarization along ascending orbits. Their overlapping coverage over the Datong--Shuozhou region, shown in Figure~\ref{fig:aoi}(a), enables the formation of three repeat-pass interferometric pairs with temporal baselines of 1, 3, and 58 days.

For the mining area, we also use a 12-day S-1 pair acquired on 3 and 15 March 2026 (Table~\ref{tab:sar_datasets}). Its acquisition interval brackets the one-day LT-4 pair of 9--10 March. We compare the locations of phase anomalies across the two sensors.

\subsection{Repeat-pass orbital separation and interferometric geometry}

We compare the spatial separation of repeat trajectories derived from TLE data with the range geometric decorrelation scale in Section~2.1. In the orbit plots, the term \emph{repeat-pass baseline estimate} denotes the separation of corresponding orbital positions. The perpendicular baseline $B_\perp$ for a particular ground target additionally depends on the imaging times and the projection in Equation~\eqref{eq:baseline_los_components}.

\begin{table}[htbp]
    \centering
    \caption{Parameters and theoretical baseline ranges
    for LT-4 repeat-pass interferometry.}
    \label{tab:theoretical_parameters}
    \small
    \begin{tabular}{lcc}
        \hline
        Parameter & Symbol & Value \\
        \hline
        Radar wavelength
        & $\lambda$ & 0.239834~m \\

        Processed range bandwidth
        & $W_r$ & 30~MHz \\

        Nominal orbital altitude
        & $H$ & 36\,000~km \\

        Mean Earth radius
        & $R_e$ & 6371~km \\

        Incidence angle
        & $\theta_i$ & $20^\circ$--$50^\circ$ \\
        \hline
        Critical perpendicular baseline
        & $B_{\perp,\mathrm{crit}}$ & 317--1087~km \\

        Reference perpendicular baseline
        & $0.1B_{\perp,\mathrm{crit}}$ & 31.7--108.7~km \\
        \hline
    \end{tabular}
\end{table}

\begin{figure}[!htbp]
    \centering
    \begin{minipage}[b]{0.48\textwidth}
\centering
        \includegraphics[width=0.93\textwidth]{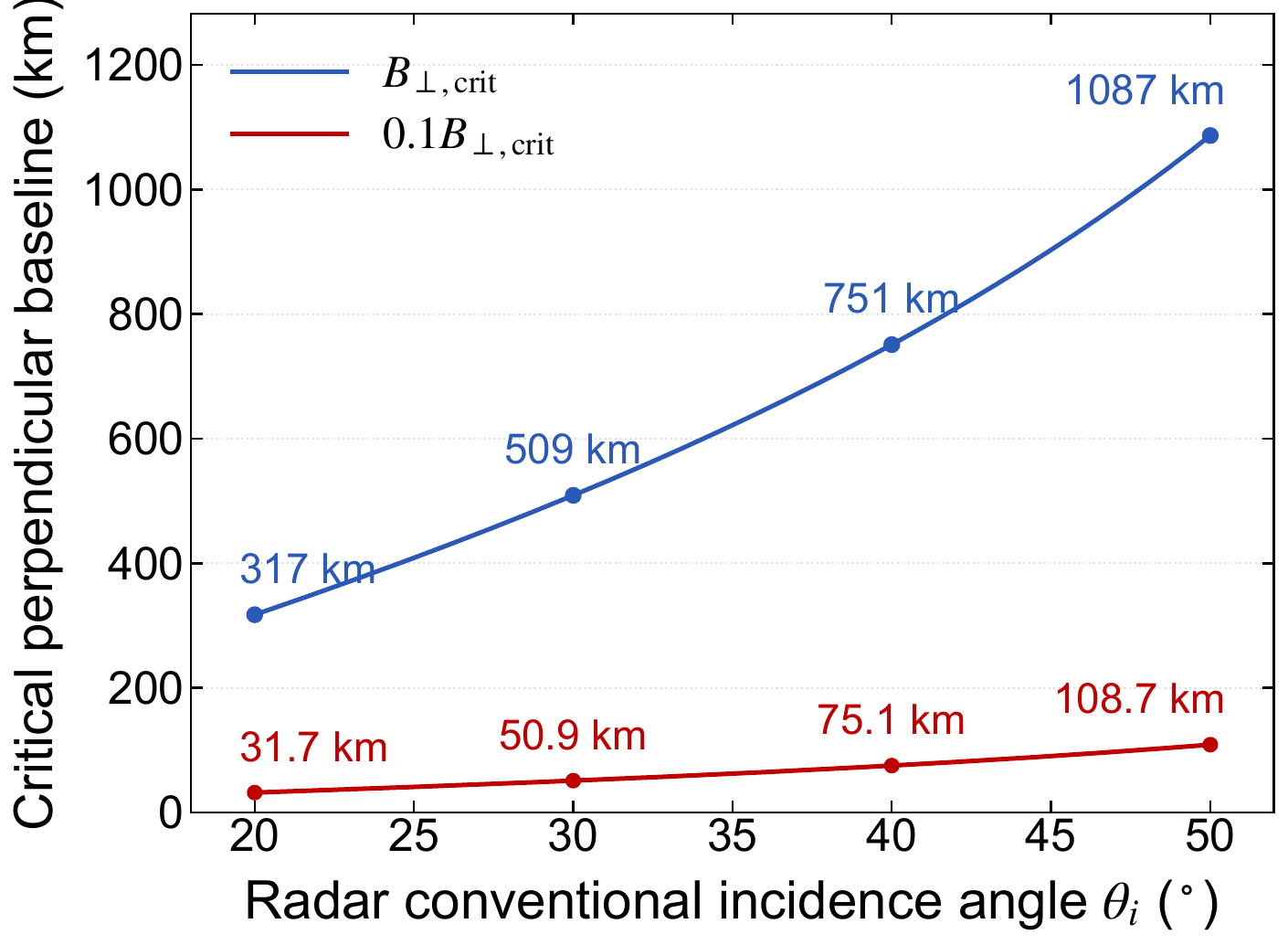}
\par\smallskip (a)
\end{minipage}
\hfill
\begin{minipage}[b]{0.48\textwidth}
\centering
        \includegraphics[width=0.95\textwidth]{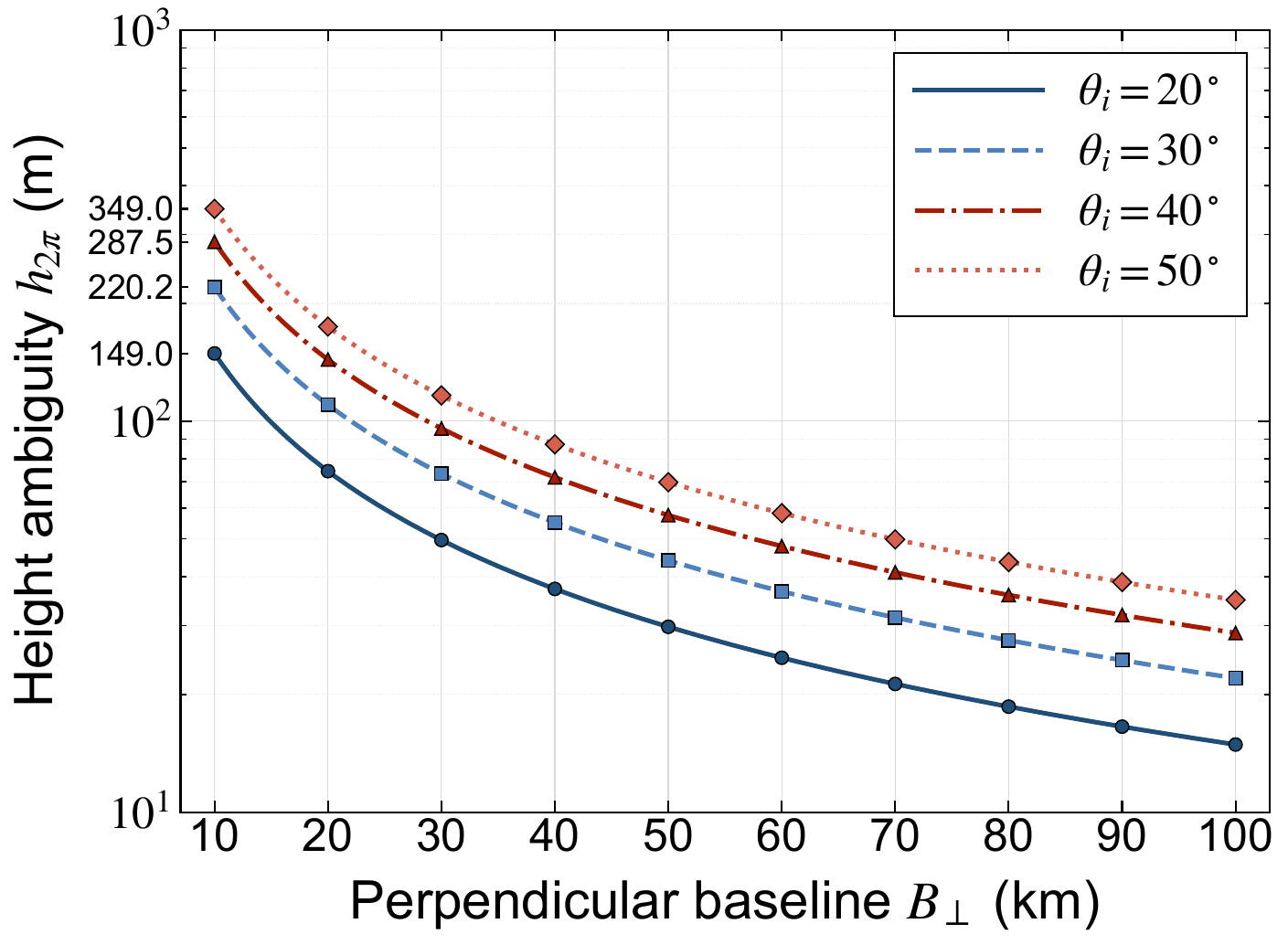}
\par\smallskip (b)
\end{minipage}

    \caption{Theoretical variations in critical perpendicular baseline and height of ambiguity for LT-4 GEO InSAR.
    (a) Variations in the critical perpendicular baseline $B_{\perp,\mathrm{crit}}$ and the reference baseline scale $0.1B_{\perp,\mathrm{crit}}$ with incidence angle.
    (b) Variation of the height of ambiguity $h_{2\pi}$ with perpendicular baseline at different incidence angles. }
    \label{fig:geo_insar_theoretical_capability}
\end{figure}

The parameters used for the theoretical baseline calculations are summarized in Table~\ref{tab:theoretical_parameters}. A conventional incidence-angle range of $20^\circ$--$50^\circ$ is adopted according to the LT-4 payload design specifications \cite{Li_2025_LT4_SAR}. As shown in Figure~\ref{fig:geo_insar_theoretical_capability}(a), the critical perpendicular baseline increases nonlinearly with incidence angle. The corresponding 90\% range spectral overlap reference, $0.1B_{\perp,\mathrm{crit}}$, increases from 31.7 to 108.7~km.

Figure~\ref{fig:geo_insar_theoretical_capability}(b) further shows the variation in height of ambiguity with perpendicular baseline at different incidence angles. For perpendicular baselines of 10 to 100 km, the height of ambiguity ranges from 14.9 to 349.0~m, depending on the incidence angle. At a fixed incidence angle, $h_{2\pi}$ is inversely proportional to $|B_\perp|$ and decreases as the perpendicular baseline increases. Conversely, for a fixed perpendicular baseline, $h_{2\pi}$ increases with incidence angle. For a given DEM height error, a larger $h_{2\pi}$ corresponds to a smaller residual topographic phase, thereby reducing its effect on the extraction of the deformation phase.

\begin{figure}[!htbp]
    \centering
    \includegraphics[width=0.90\textwidth]{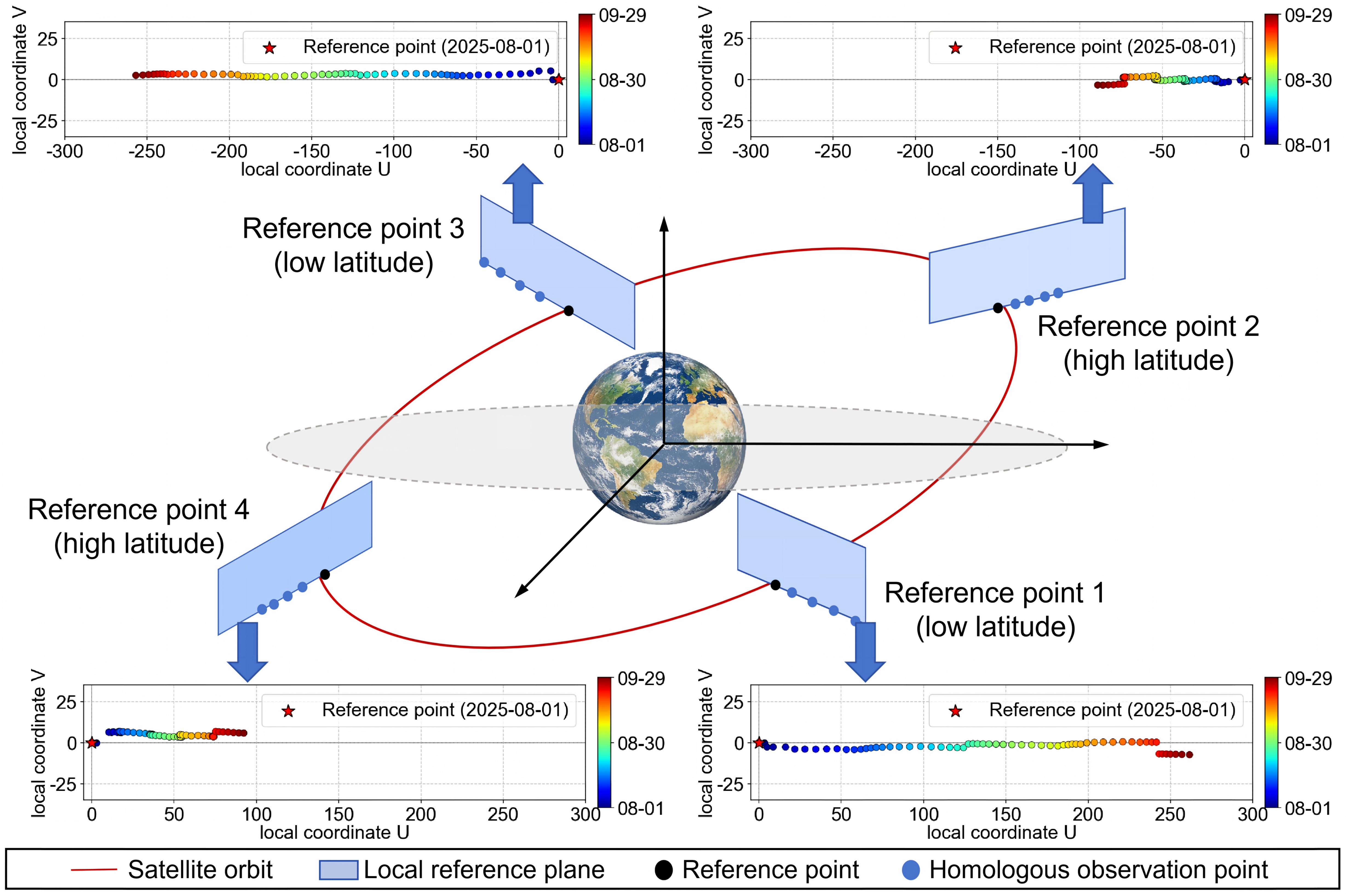}
    \caption{TLE-derived repeat-pass orbital geometry for baseline estimation. Four representative reference positions are selected along the orbit, and local reference planes are constructed to identify the corresponding orbital positions on repeat cycles. Local coordinates $U$ and $V$ are in kilometers. }
    \label{fig:tle_baseline_evaluation}
\end{figure}

We propagated LT-4 TLE sets covering 1 August to 1 October 2025. At each of four reference positions on the initial orbit, we identified corresponding positions on subsequent cycles using a common local reference plane (Figure~\ref{fig:tle_baseline_evaluation}). Points 2 and 4 lie on higher-latitude segments, and points 1 and 3 lie on lower-latitude segments. We calculated the distance from each crossing to the initial crossing and the distance between successive crossings. Given the accuracy limitations of TLE data \cite{Wang_TLE_2009,Xu_TLE_2019,Hallgarten_TLE_2025}, we use these distances to characterize the scale and evolution of repeat-pass separation.

\begin{figure}[!t]
    \centering
    \begin{minipage}[b]{0.48\textwidth}
\centering
        \includegraphics[width=\linewidth]{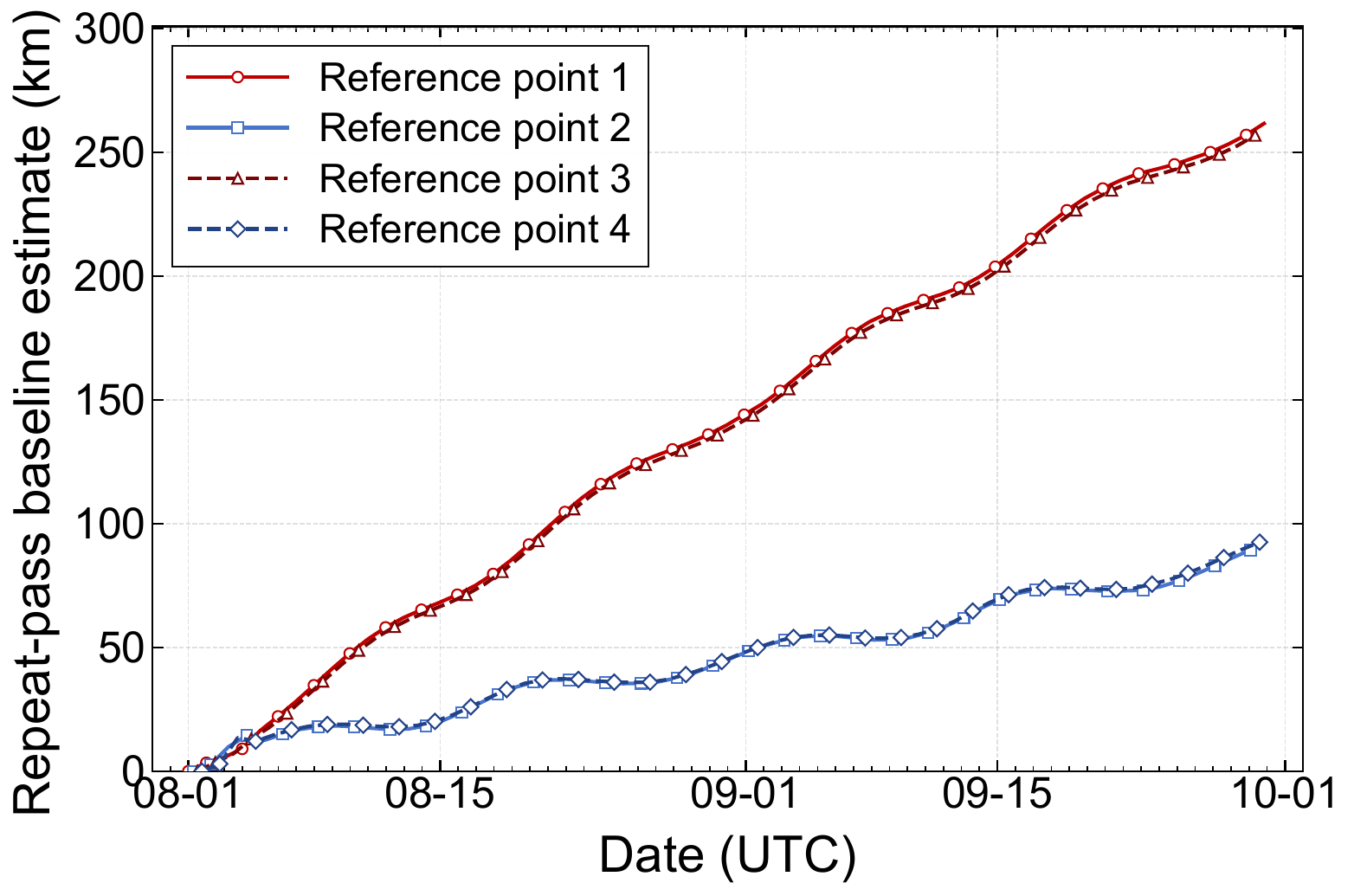}
\par\smallskip (a)
\end{minipage}
\hfill
\begin{minipage}[b]{0.48\textwidth}
\centering
        \includegraphics[width=\linewidth]{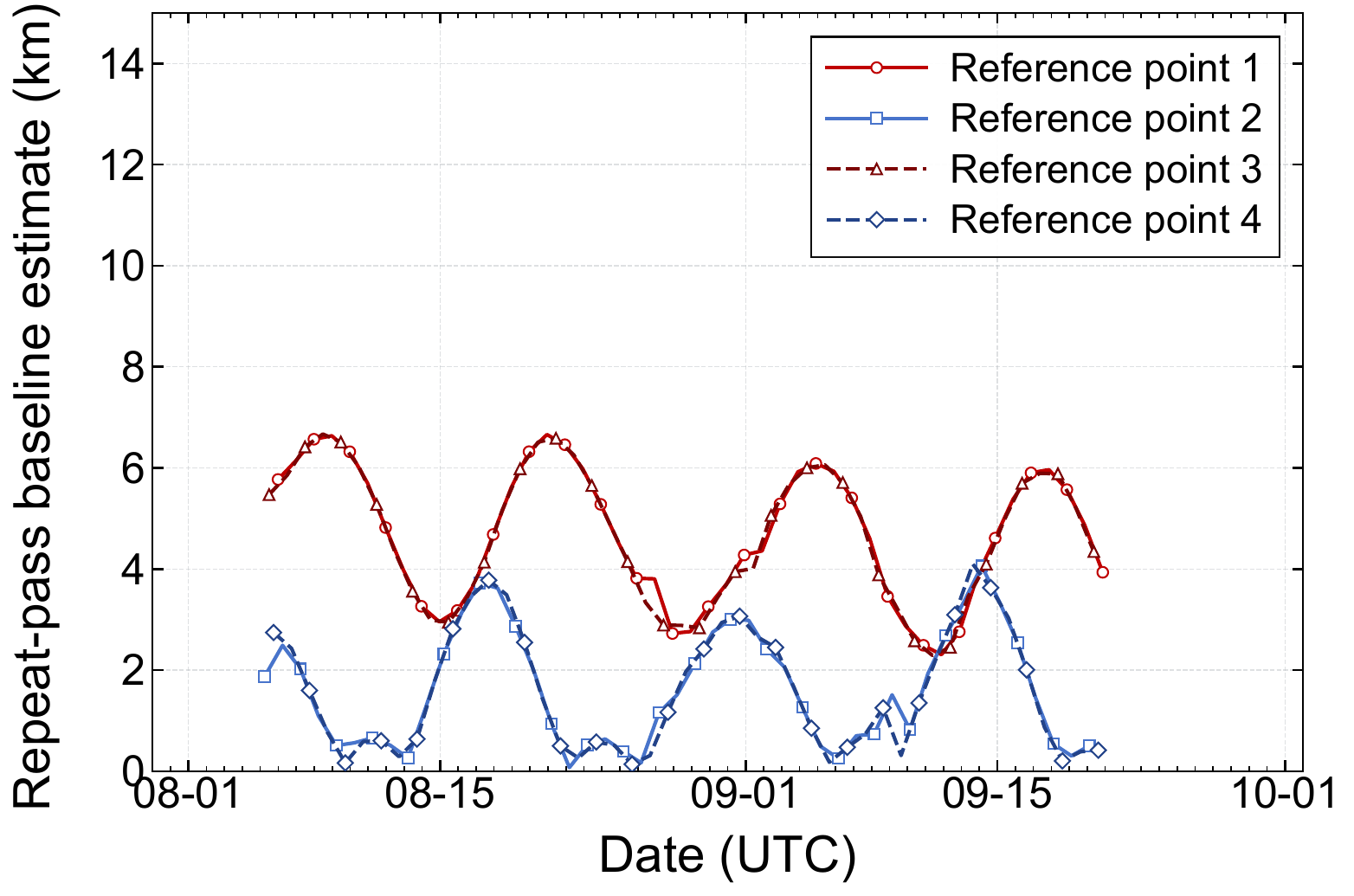}
\par\smallskip (b)
\end{minipage}
\par\medskip
\begin{minipage}[b]{0.48\textwidth}
\centering
        \includegraphics[width=\linewidth]{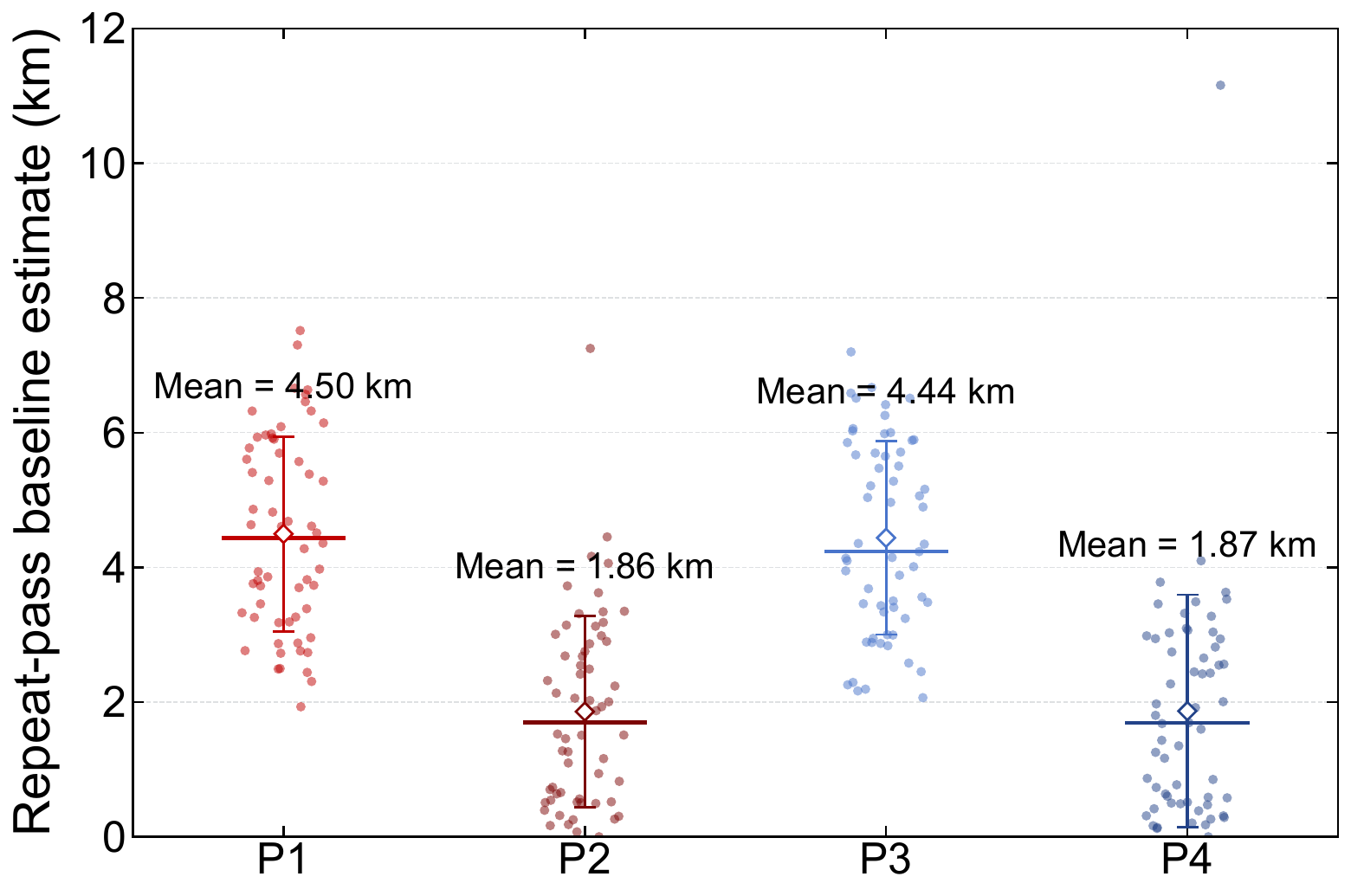}
\par\smallskip (c)
\end{minipage}
\hfill
\begin{minipage}[b]{0.48\textwidth}
\centering
        \includegraphics[width=\linewidth]{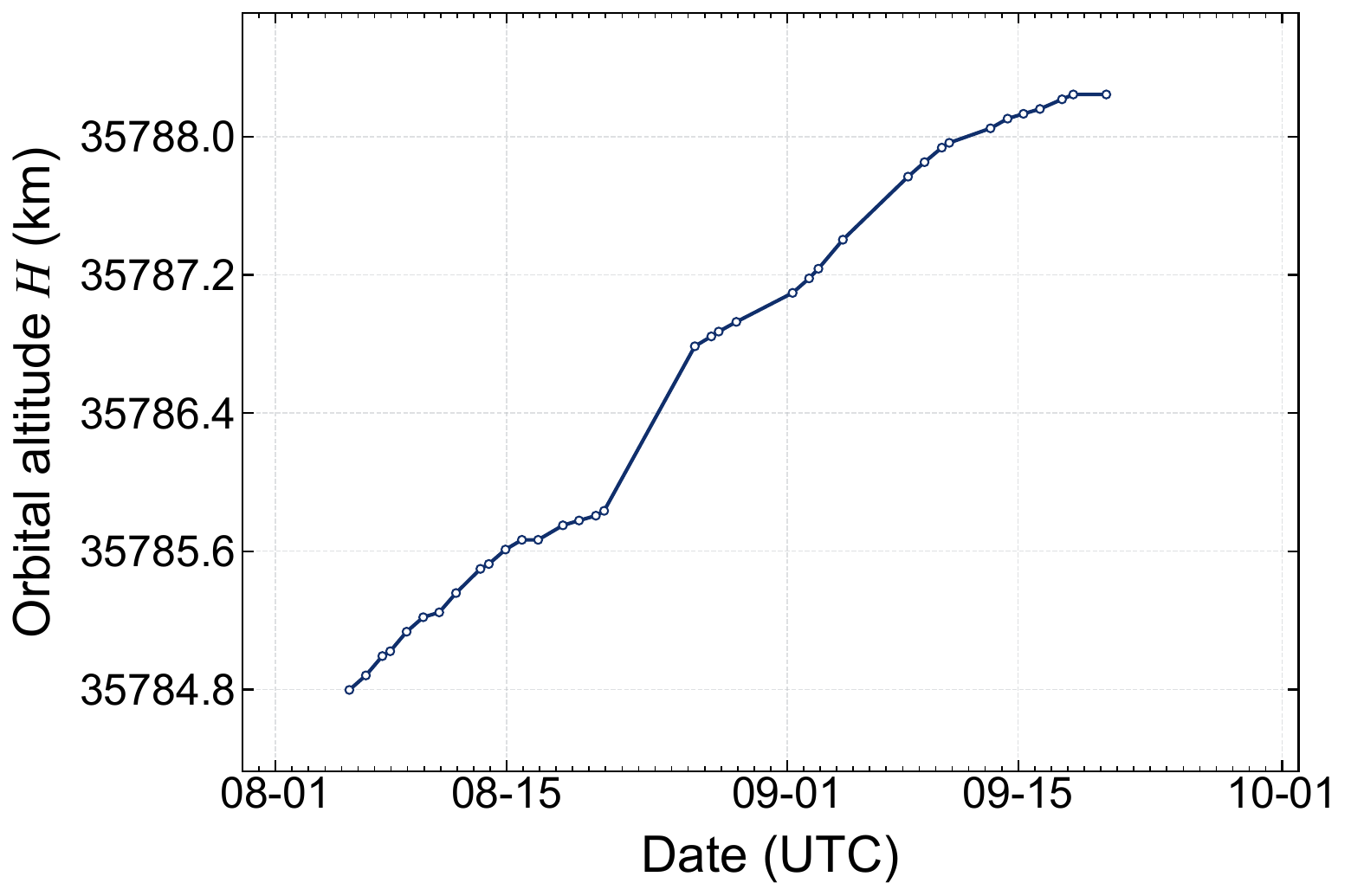}
\par\smallskip (d)
\end{minipage}

    \caption{TLE-derived repeat-pass baseline evolution, statistical distribution, and orbital-altitude variation of LT-4.
    (a)
    Repeat-pass baseline estimates relative to the initial reference cycle at four representative orbital positions.
    (b)
    Time series of adjacent-cycle separation for part of the study period.
    (c)
    Statistical distribution of the repeat-pass baseline estimates between adjacent cycles at the four reference positions.
    (d)
    Orbital altitude $H$ of LT-4 during the interval shown in (b). }
    \label{fig:geo_sar_orbital_separation}
\end{figure}

Figure~\ref{fig:geo_sar_orbital_separation}(a) shows the cumulative TLE-derived repeat-pass baseline estimate relative to the initial reference cycle. Over approximately two months, the baseline estimates at reference points 1 and 3 increase to about 250--260 km, whereas those at reference points 2 and 4 reach about 90 km. The different accumulation rates at the four reference points indicate that the long-term repeat-pass orbital separation of LT-4 increases with time and varies with orbital position.

The separations between adjacent cycles are much smaller (Figure~\ref{fig:geo_sar_orbital_separation}(b)). At points 1 and 3, most values are between approximately 3 and 7~km, whereas at points 2 and 4 most are within 0--4~km. The respective means at points 1 and 3 are 4.50 and 4.44~km, compared with 1.86 and 1.87~km at points 2 and 4 (Figure~\ref{fig:geo_sar_orbital_separation}(c)). Thus, even at the same repeat interval, mean separation differs by a factor of approximately 2.4 between the two sets of orbital positions. The adjacent-cycle separations oscillate while the orbital altitude generally increases over the interval shown in Figure~\ref{fig:geo_sar_orbital_separation}(d).

At all four positions the mean adjacent-cycle separation is small compared with the 31.7--108.7~km reference scale. The larger separation accumulated over several weeks indicates that pair selection at longer intervals should account for the orbital position as well as elapsed time.

\subsection{GEO SAR interferograms}

\begin{figure}[!htbp]
    \centering
    \includegraphics[width=1.0\textwidth]{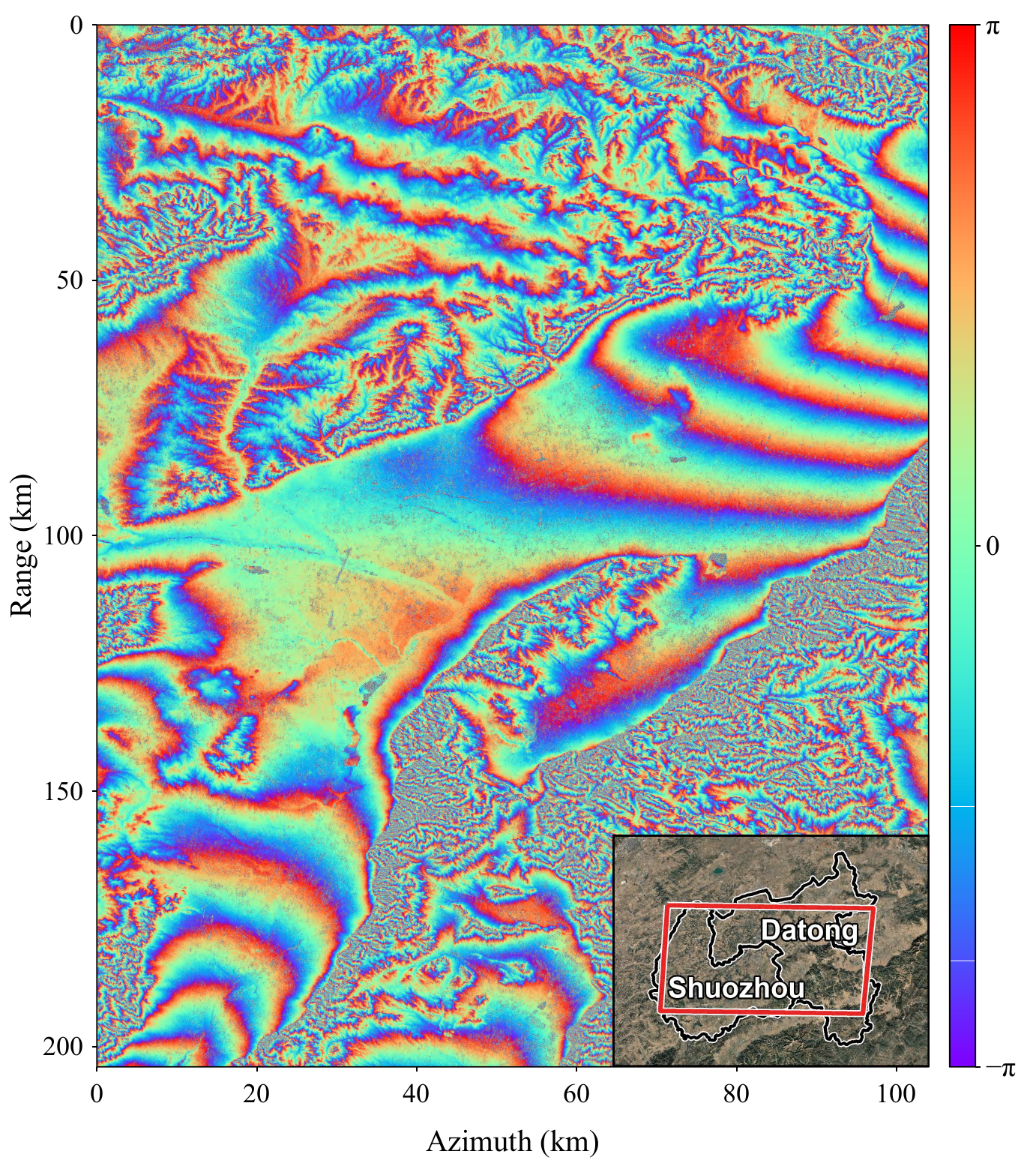}
    \caption{Wide-area wrapped interferogram generated from LT-4 repeat-pass acquisitions on 9 and 10 March 2026, with a 1-day temporal baseline. The displayed area covers approximately $200~\mathrm{km} \times 100~\mathrm{km}$. }
    \label{fig:phase_20260309_20260310_interfero_crop_local}
\end{figure}

We formed a series of repeat-pass interferograms from multi-temporal LT-4 acquisitions. Figure~\ref{fig:phase_20260309_20260310_interfero_crop_local} shows the one-day interferogram for 9--10 March 2026. Distinct fringes extend across the basin and into the surrounding hills over a scene measuring approximately 200~km in range and 100~km in azimuth.

\begin{figure}[!htbp]
    \centering
    \includegraphics[width=0.82\linewidth]{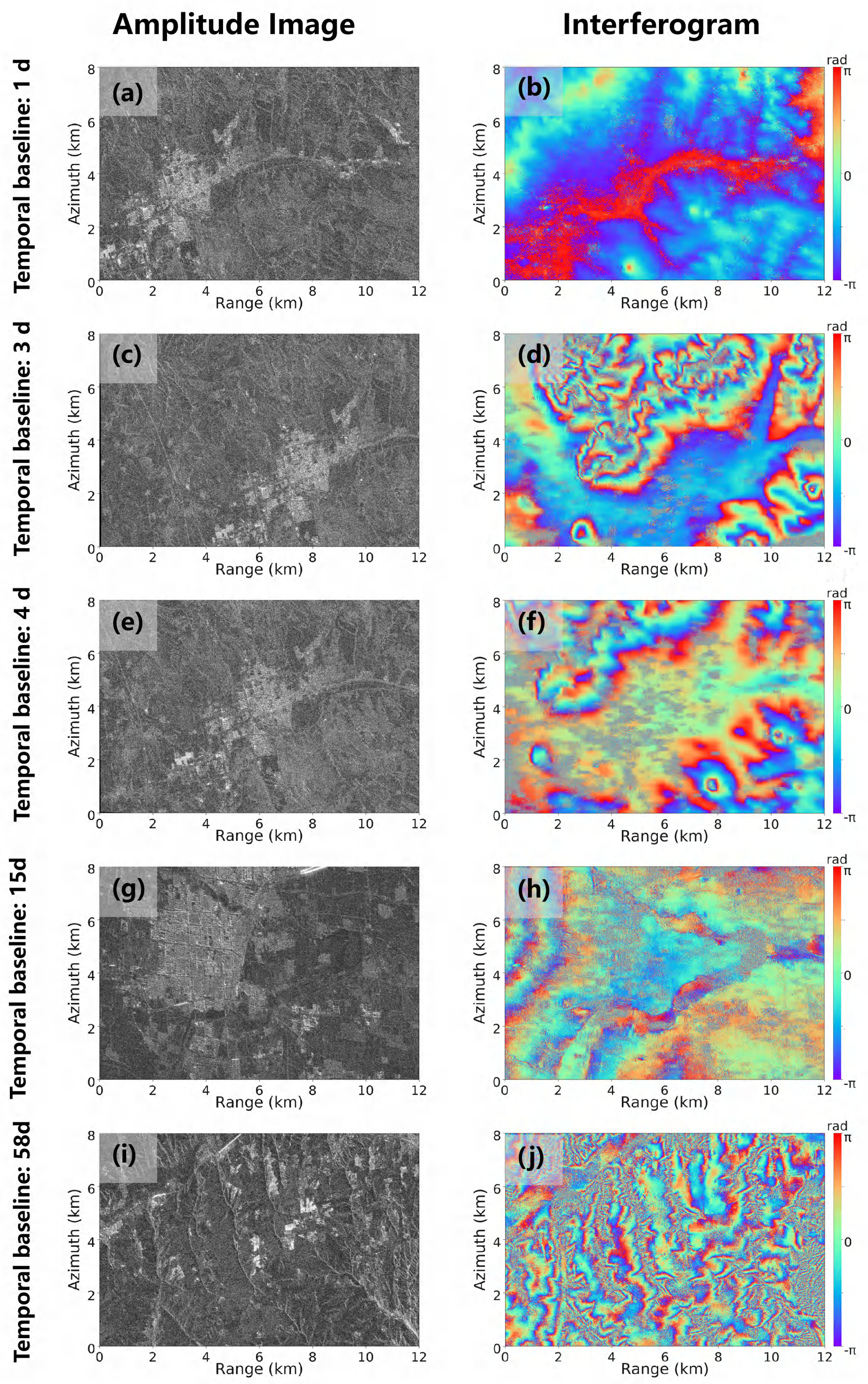}
    \caption{LT-4 amplitude images and wrapped interferograms at different temporal baselines. The flat-Earth phase has been removed and the topographic phase retained. The 4- and 15-day examples illustrate additional repeat intervals.}
    \label{fig:lt4_multi_area_interferograms}
\end{figure}

\begin{figure}[htbp]
    \centering
    \includegraphics[width=0.97\textwidth]{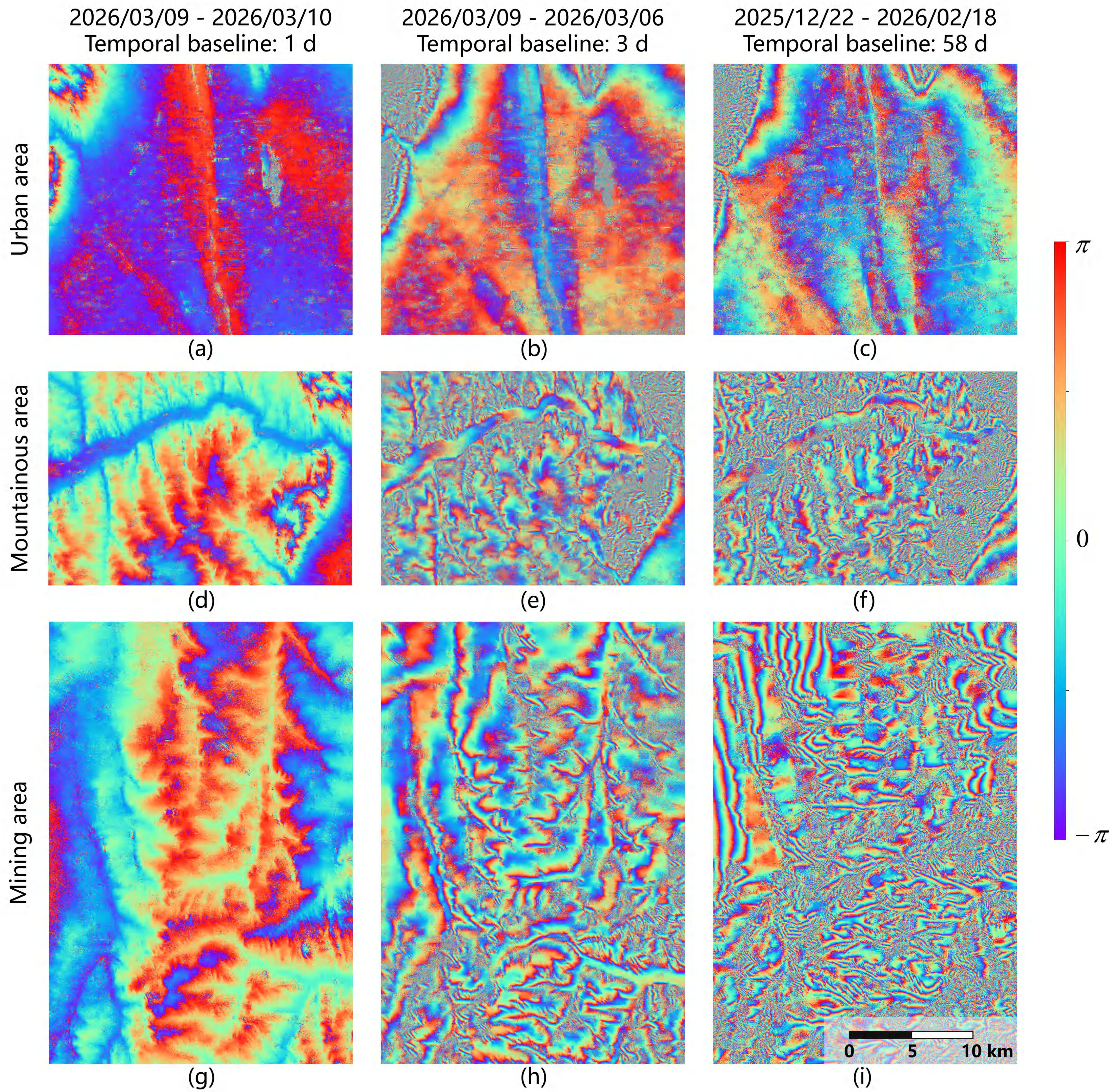}
    \caption{Wrapped LT-4 interferometric phase after flat-Earth phase removal, with the topographic phase retained, over three representative surface types and temporal baselines.
    (a)--(c) Urban area R1,
    (d)--(f) mountainous area R2, and
    (g)--(i) mining area R3.
    The three columns correspond to temporal baselines of 1, 3, and 58 days, respectively. }
    \label{fig:insar_results}
\end{figure}

Figure~\ref{fig:lt4_multi_area_interferograms} illustrates the variety of phase patterns observed at different temporal baselines. For a comparison over the same three subregions, we use the pairs listed in Table~\ref{tab:sar_datasets} (Figure~\ref{fig:insar_results}).

As shown in Figure~\ref{fig:insar_results}, the wrapped phase patterns differ across the three regions. In R1, the fringe patterns suggest higher interferometric coherence in built-up areas than over the lake, where the phase appears largely random. In the mountainous and mining areas, the interferometric phase shows a clear correspondence with the local terrain relief, indicating that the topographic phase is well preserved. 

\FloatBarrier
Among the three pairs, fringe density increases with temporal baseline, especially on mountain slopes. This pattern is consistent with the greater topographic sensitivity expected for larger $|B_\perp|$ and smaller $h_{2\pi}$ (Equation~\eqref{eq:height_ambiguity}). The TLE time series in Section~3.2 predates these acquisitions. The observed fringe density therefore cannot be attributed to temporal separation alone or used to infer the perpendicular baseline of an individual pair.

\begin{figure}[!htbp]
    \centering
    \begin{minipage}[b]{0.47\textwidth}
\centering
        \includegraphics[width=\textwidth]{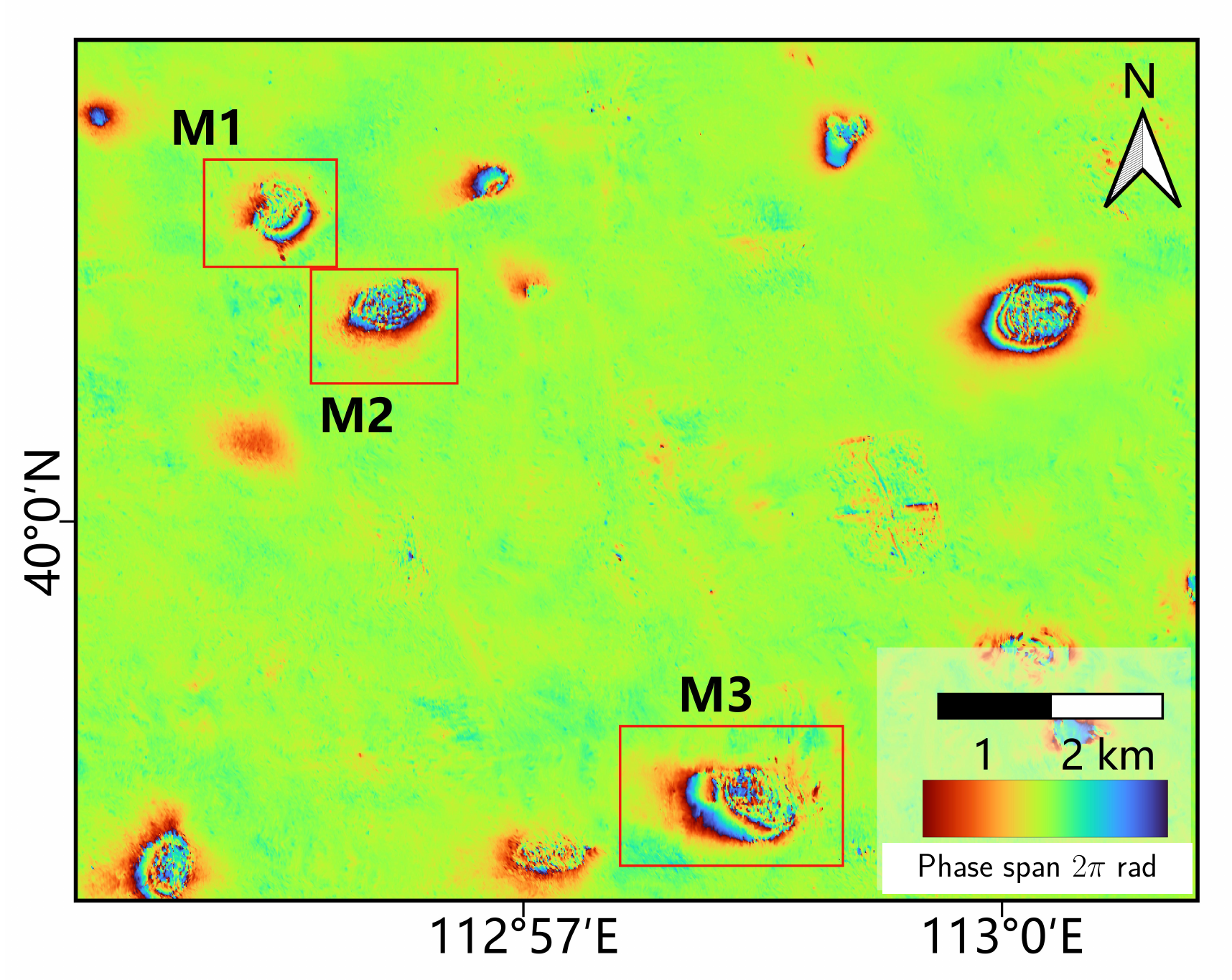}
\par\smallskip (a)
\end{minipage}
\hfill
\begin{minipage}[b]{0.47\textwidth}
\centering
        \includegraphics[width=\textwidth]{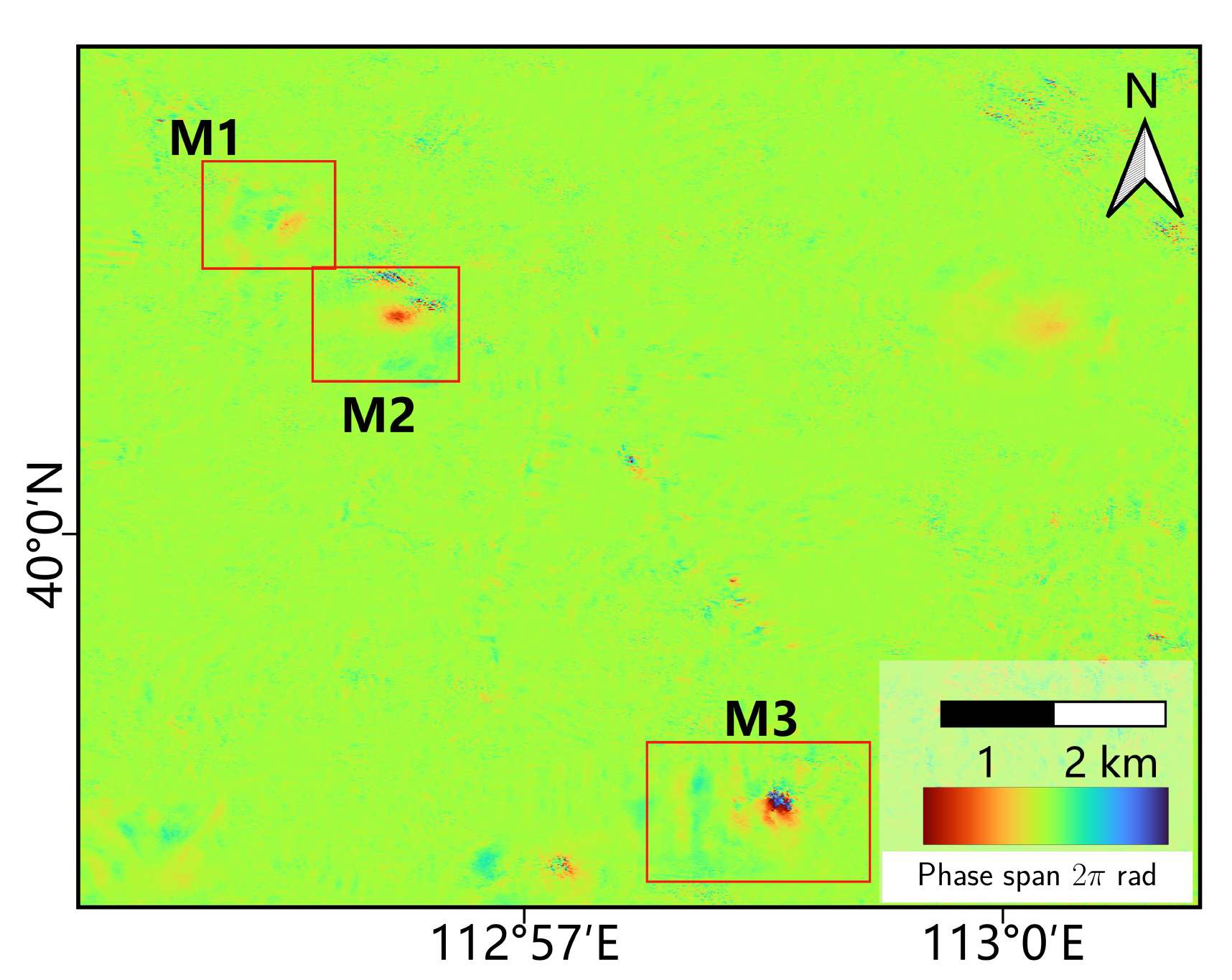}
\par\smallskip (b)
\end{minipage}

    \caption{Comparison of S-1 and LT-4 interferometric results over the mining area after removal of the flat-Earth and topographic phases. The red boxes mark sites M1--M3. Each color scale spans one wrapped phase cycle.
    (a)
    S-1 result for 3--15 March 2026.
    (b)
    LT-4 result for 9--10 March 2026.}
    \label{fig:s1_lt4}
\end{figure}

\begin{figure}[!htbp]
    \centering
    \includegraphics[width=0.9\textwidth]{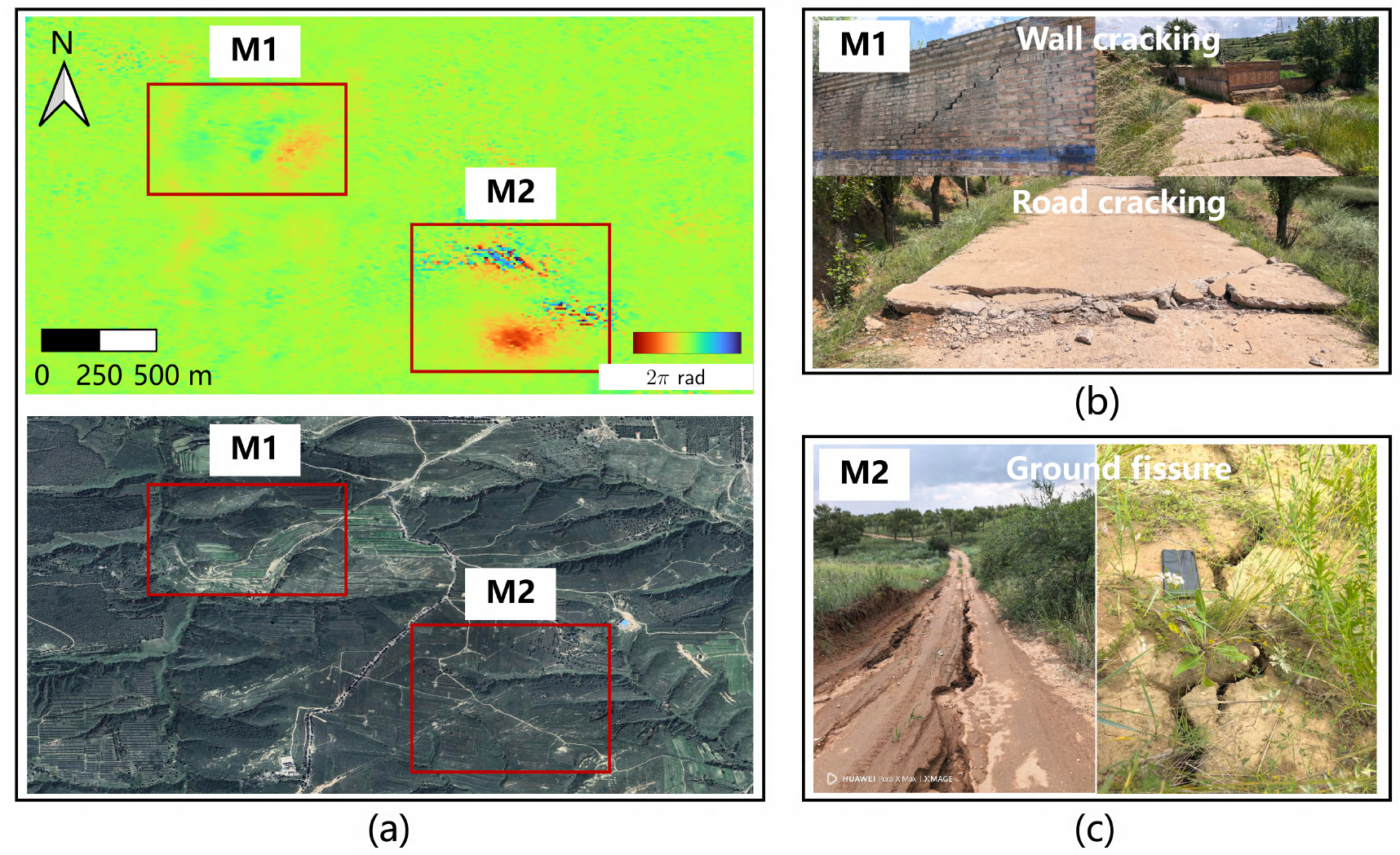}
    \caption{LT-4 interferometric result and field investigations in the M1 and M2 areas.
    (a) Spatial locations of M1 and M2 in the LT-4 interferometric result.
    (b) Field observations in M1 showing wall cracking and road cracking.
    (c) Field observations in M2 showing ground fissures and local surface cracking. }
    \label{fig:m1_m2}
\end{figure}

\begin{figure}[!htbp]
    \centering
    \includegraphics[width=0.9\textwidth]{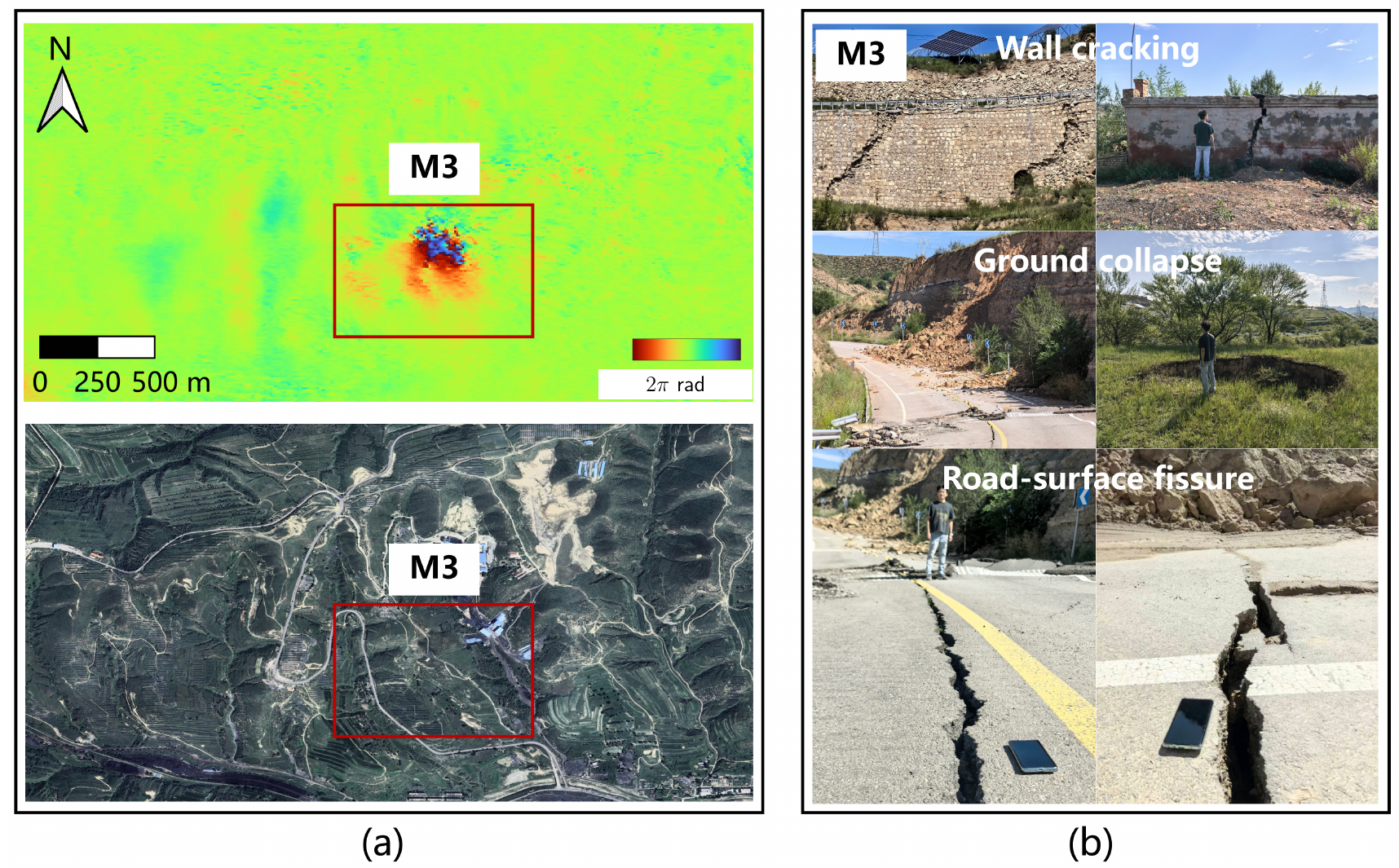}
    \caption{LT-4 interferometric result and field investigations in the M3 area.
    (a) Spatial location of M3 in the LT-4 interferometric result.
    (b) Field observations in M3 showing wall cracking, local ground collapse, ground fissures, and pavement fractures.}
    \label{fig:m3}
\end{figure}

After flat-Earth and topographic phase removal, the one-day LT-4 interferogram shows localized phase variations at three sites, M1--M3, that also exhibit anomalies in the 12-day S-1 interferogram (Figure~\ref{fig:s1_lt4}). The LT-4 feature is most pronounced at M3 and less distinct at M1. The different radar wavelengths, viewing geometries, and observation intervals preclude a direct comparison of phase magnitudes.

Field investigations at M1 and M2 revealed localized wall cracks, road damage, and ground fissures, with no obvious large-scale subsidence or collapse (Figure~\ref{fig:m1_m2}). The origin of the weaker phase anomalies at these sites remains uncertain.

At M3, the concentrated LT-4 phase anomaly coincides with an area of wall cracking, local ground collapse, continuous ground fissures, and pronounced pavement fractures (Figure~\ref{fig:m3}). The damage is consistent with mining-induced subsidence in this area.

The field observations establish the presence of damage but do not date its onset to the one-day LT-4 interval. Atmospheric delay, residual topographic phase, and changes in scattering may also contribute to the observed signal. The comparison therefore supports a spatial interpretation of the phase anomalies without establishing a displacement magnitude or rate.

\FloatBarrier
\section{Discussion}
\subsection{Orbit separation from TLEs and product metadata}

To assess the reliability of TLE data for GEO InSAR capability evaluation, the TLE-derived orbit states were compared with the orbit states provided in the product metadata (XML files) of LT-4 SLC acquisitions on 9 and 10 March 2026. The TLE-derived and XML metadata orbits were first transformed to a common coordinate and time reference. They were then expressed in the same local orbital frame. The comparison focuses on the magnitude of the positional differences between the two orbit datasets and the consistency of the estimated repeat-pass orbital separation.

\begin{figure}[!htbp]
    \centering

    \begin{minipage}[b]{0.49\textwidth}
\centering
        \includegraphics[width=\linewidth]{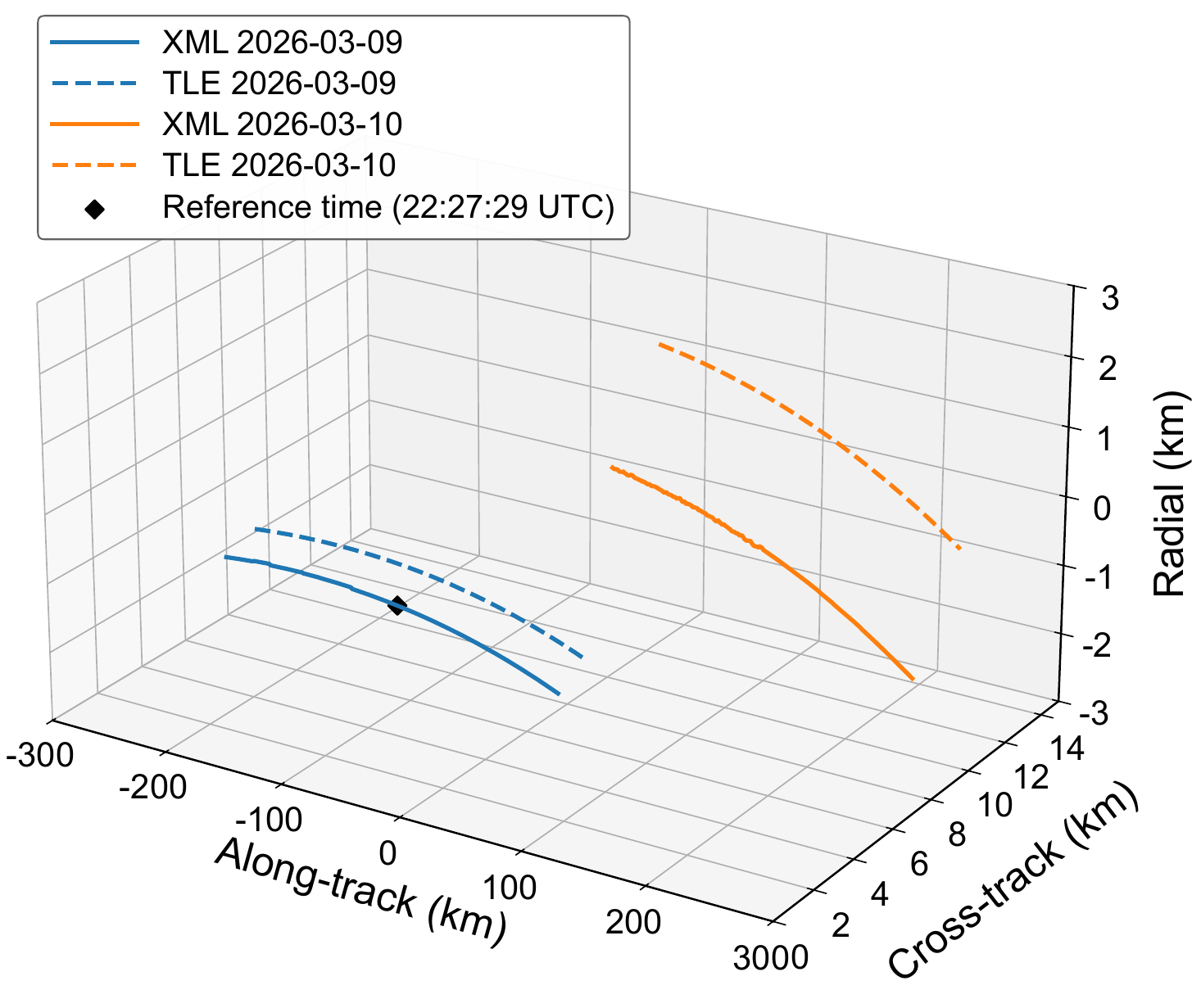}
\par\smallskip (a)
\end{minipage}
\hfill
\begin{minipage}[b]{0.49\textwidth}
\centering
        \includegraphics[width=\linewidth]{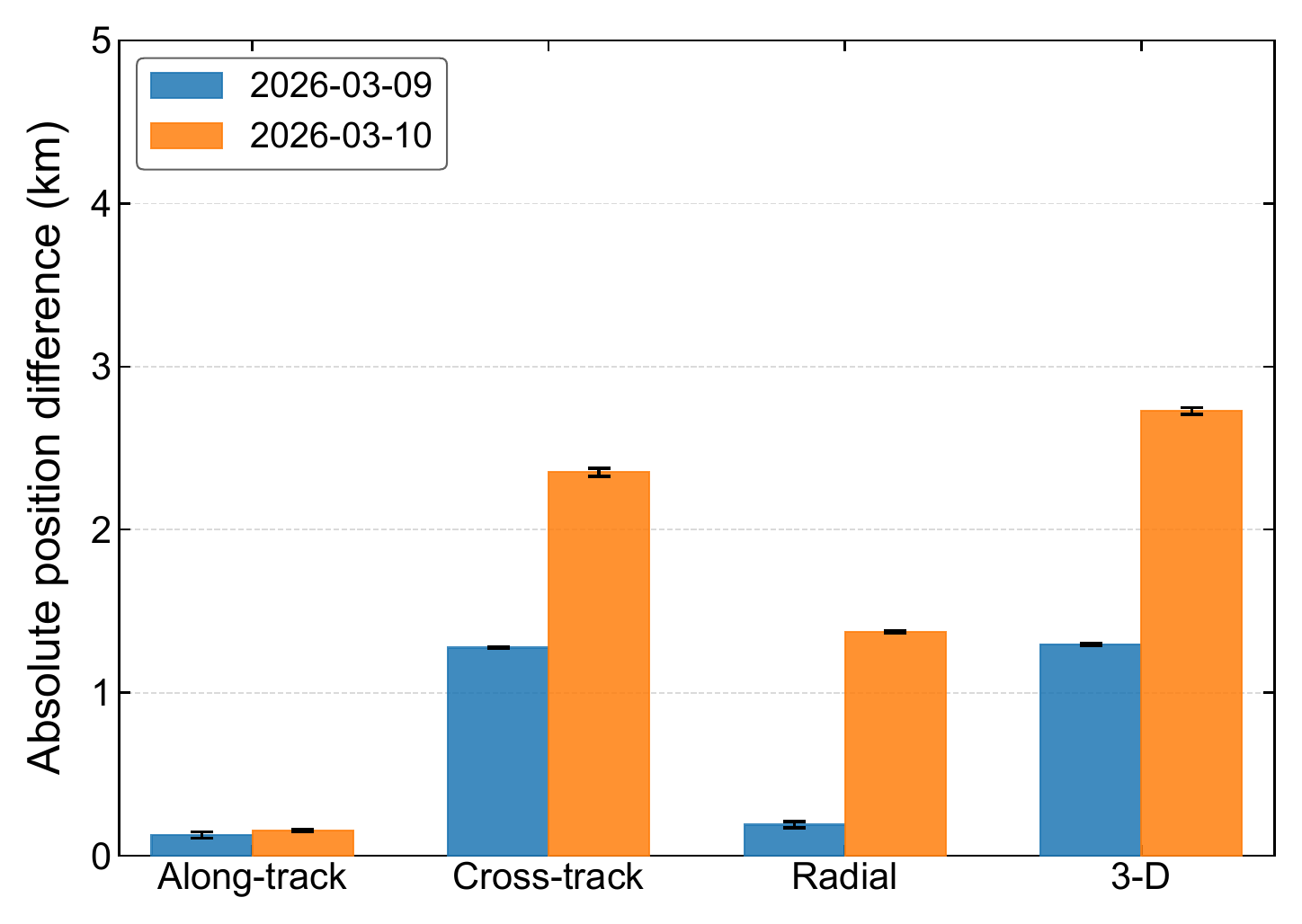}
\par\smallskip (b)
\end{minipage}

    \caption{Comparison of the TLE-derived and XML metadata orbits of LT-4.
    (a)
    Orbit segments on 9 and 10 March 2026 expressed in a common local orbital frame.
    (b)
    Mean absolute position differences between the TLE-derived and XML metadata orbits in the along-track, cross-track, radial, and 3-D components. Error bars denote one standard deviation.}
    \label{fig:tle_xml_orbit_validation}
\end{figure}

As shown in Figure~\ref{fig:tle_xml_orbit_validation}(a), the TLE-derived and XML metadata orbits show consistent variations over the same time interval in the local orbital frame. Figure~\ref{fig:tle_xml_orbit_validation}(b) shows mean three-dimensional position differences of approximately 1.3 and 2.7~km on the two dates, respectively. These differences cannot be attributed solely to TLE errors, as they may also include effects from reference-frame transformation, temporal interpolation, and uncertainties in the metadata orbit states.

For 9--10 March 2026, the TLE and metadata orbits give repeat-pass separation estimates of 10.32 and 9.18~km, respectively. The difference of 1.14~km leaves both estimates below the smallest reference scale of 31.7~km. This single comparison supports the use of TLEs for preliminary screening. Precise topographic phase compensation still requires the imaging geometry of each pair.

The distinction between spectral overlap and height sensitivity matters for pair selection. For example, at an incidence angle of $20^\circ$, an assumed $|B_\perp|$ of 10~km gives approximately 96.8\% range spectral overlap and a height of ambiguity of 149~m. At 100~km, the corresponding values are 68.5\% and 14.9~m (Equations~\eqref{eq:baseline_coherence} and~\eqref{eq:height_ambiguity}). These model calculations illustrate how an interferometric pair can retain substantial range overlap while becoming much more sensitive to terrain errors. Actual coherence also depends on azimuth spectral overlap, temporal changes, and coregistration.

\subsection{Coregistration and interferometric coherence}

\begin{figure}[!htbp]
    \centering
    \includegraphics[width=0.9\textwidth]{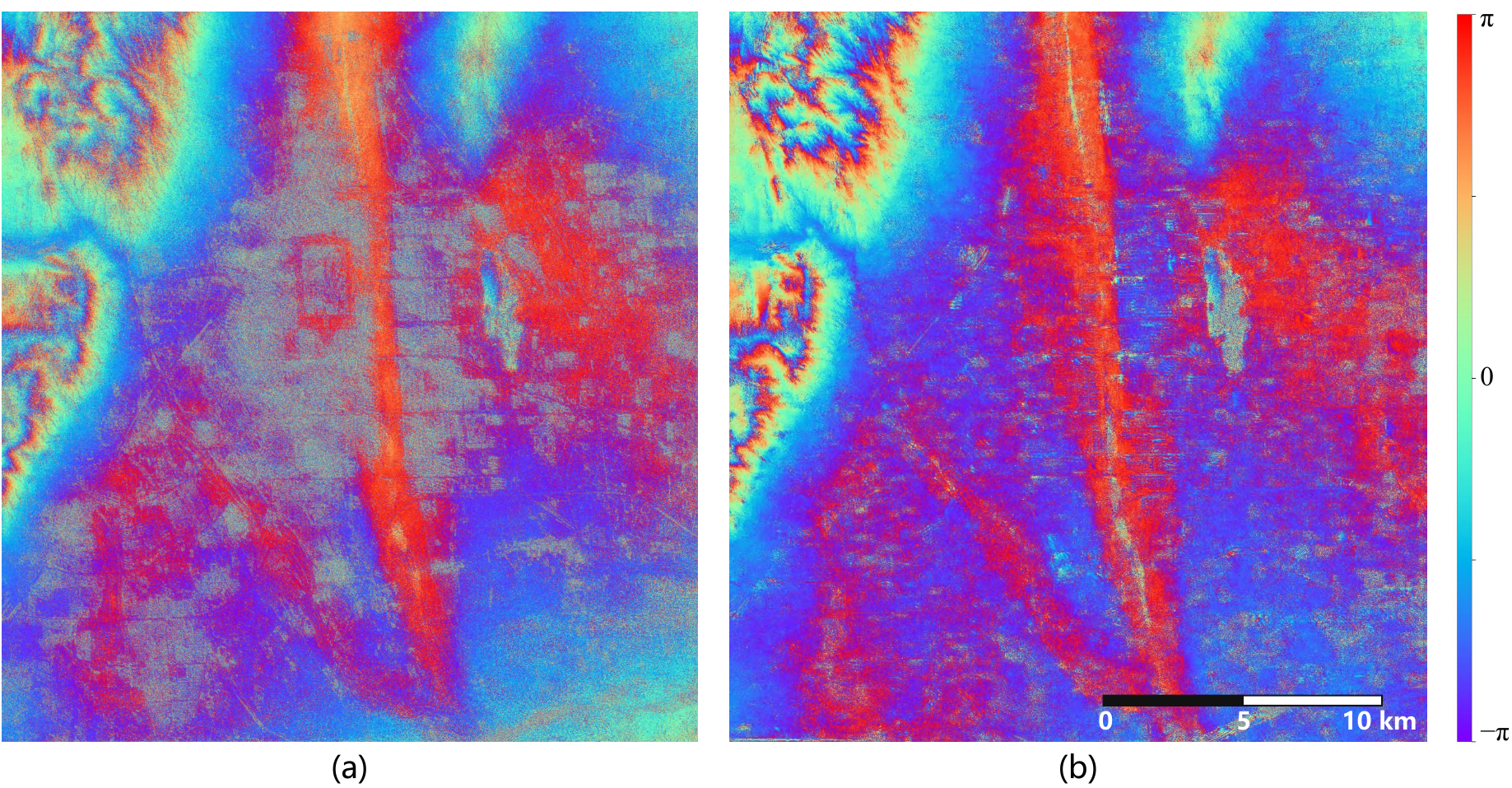}
    \caption{Goldstein-filtered wrapped phase over Datong and the surrounding mountains for 9--10 March 2026. (a) Conventional coregistration. (b) Affine coregistration with iterative local residual correction.}
    \label{fig:coregistration_performance}
\end{figure}

Figure~\ref{fig:coregistration_performance} compares the Goldstein-filtered wrapped phase obtained with conventional coregistration and with the affine and local corrections described in Section~2.3. The test area includes strong scatterers in Datong City and mountain slopes with pronounced topographic variations.

In Figure~\ref{fig:coregistration_performance}(a), the phase appears noisy even in built-up areas containing strong scatterers. In Figure~\ref{fig:coregistration_performance}(b), better-defined fringes over the urban area and parts of the surrounding mountainous regions suggest higher interferometric coherence. Patches of irregular phase remain on some slopes.

The affine model captures scene-scale differences between the two images, while the residual lookup table accommodates local offsets. The comparison suggests that residual misregistration contributes to a loss of coherence under nonparallel repeat-pass geometry. The filtered phase maps provide only indirect, qualitative evidence of improved coherence. Independent residual offsets would be needed to quantify registration accuracy, and coherence should be evaluated before phase filtering.

\FloatBarrier
\section{Conclusions}

This study investigated the repeat-pass interferometric capability of LT-4 using theoretical analysis, TLE-derived orbit data, and multi-temporal SLC observations. The results demonstrate the feasibility of short-revisit GEO SAR interferometry under realistic orbital and imaging conditions. The main findings are summarized as follows.

\begin{itemize}

\item LT-4 provides favorable geometric conditions for repeat-pass interferometry. For the representative system parameters used in this study, the critical perpendicular baseline ranges from approximately 317 to 1087~km for incidence angles of $20^{\circ}$--$50^{\circ}$. The corresponding $0.1B_{\perp,\mathrm{crit}}$ reference scale for 90\% range spectral overlap ranges from 31.7 to 108.7~km. In comparison, mean TLE-derived separation between adjacent cycles ranged from 1.86 to 4.50~km. Over two months, separation from the initial cycle reached approximately 260~km at the lower-latitude positions and 90~km at the higher-latitude positions. Both orbital position and repeat interval should therefore be considered when selecting interferometric pairs.

\item A new GEO InSAR processing algorithm was developed and successfully applied to real LT-4 SLC data. The coregistration method combines robust affine modeling with iterative local residual correction to account for the large and spatially varying offsets caused by nonparallel repeat-pass tracks. LT-4 acquisitions yielded a series of wrapped interferograms at different temporal baselines over urban, mountainous, and mining areas. The one-day interferogram covers approximately $200\,\mathrm{km}\times100\,\mathrm{km}$. For this pair, coherence over the urban area and parts of the surrounding mountains appears higher than with conventional coregistration. Terrain-related fringes are denser in the two longer-interval pairs, particularly in mountainous areas.

\item One-day LT-4 observations show potential for monitoring anomalous ground deformation in mining areas. After the removal of the flat-Earth and topographic phases, localized phase anomalies were identified at three sites (M1--M3). These anomalies show good spatial agreement with those in the 12-day S-1 interferogram. Field investigations further identified ground fissures, wall cracking, road damage, and local ground collapse. The most pronounced phase anomaly was observed at M3, where the field evidence is consistent with mining-induced subsidence. The surveys do not establish when the damage occurred or the magnitude of any one-day displacement.

\end{itemize}

Future work will focus on precise orbit reconstruction, atmospheric and residual topographic phase correction, and phase unwrapping. These developments will support multi-temporal deformation inversion and quantitative validation against independent displacement measurements.

\section*{Acknowledgments}
We sincerely thank the Department of Remote Sensing Satellite Systems at the China Academy of Space Technology for its guidance on this research. We also thank the China Centre for Resources Satellite Data and Application for providing the LT-4 SAR data and the European Space Agency for providing the Copernicus Sentinel-1 data used in this study. We further acknowledge SpaceMapper.cn for providing access to the TLE data.

\section*{CRediT authorship contribution statement}
\textbf{Ke Wang} contributed to data curation, methodology, investigation, and writing the original draft. \textbf{Ruikang Zhai} contributed to investigation and writing the original draft. \textbf{Qingjun Zhang} and \textbf{Zhibin Wang} contributed to formal analysis and manuscript review and editing. \textbf{Jian Chen} and \textbf{Weirong Chen} contributed to resources and methodology. \textbf{Yuxiao Qin} contributed to conceptualization, supervision, investigation, and manuscript review and editing.

\section*{Funding}
This work was supported by the National Natural Science Foundation of China (Grant Nos. 42674051 and 42104039).

\section*{Declaration of competing interest}
The authors declare that they have no competing interests.

\section*{Data availability}
The TLE sets were obtained from \url{https://spacemapper.cn/}. The Sentinel-1 SLC images are available through ASF Data Search (\url{https://search.asf.alaska.edu/}). The China Centre for Resources Satellite Data and Application provided the LT-4 SAR data.

\section*{Declaration of generative AI and AI-assisted technologies in the manuscript preparation process}
The authors used ChatGPT (OpenAI) to assist with English editing, the presentation of the research objectives, and consistency checks across the text, figures, and tables. The authors take full responsibility for the content of the manuscript.


\begin{thebibliography}{99}
\small

\bibitem{Bamler_1998}
R.~Bamler, P.~Hartl, Synthetic aperture radar interferometry, Inverse Problems 14~(4) (1998) R1--R54.
https:\allowbreak{}/\allowbreak{}/\allowbreak{}doi.\allowbreak{}org/\allowbreak{}10.\allowbreak{}1088/\allowbreak{}0266-\allowbreak{}5611/\allowbreak{}14/\allowbreak{}4/\allowbreak{}001.

\bibitem{insar_review}
C.~Wang, L.~Chang, X.-S. Wang, B.~Zhang, A.~Stein, Interferometric synthetic aperture radar statistical inference in deformation measurement and geophysical inversion: A review, IEEE Geosci. Remote Sens. Mag. 12~(1) (2024) 8--35.
https:\allowbreak{}/\allowbreak{}/\allowbreak{}doi.\allowbreak{}org/\allowbreak{}10.\allowbreak{}1109/\allowbreak{}MGRS.\allowbreak{}2023.\allowbreak{}3344159.

\bibitem{Hanssen_2001}
R.~F. Hanssen, Radar Interferometry: Data Interpretation and Error Analysis, Kluwer Academic Publishers, Dordrecht, The Netherlands, 2001.
https:\allowbreak{}/\allowbreak{}/\allowbreak{}doi.\allowbreak{}org/\allowbreak{}10.\allowbreak{}1007/\allowbreak{}0-\allowbreak{}306-\allowbreak{}47633-\allowbreak{}9.

\bibitem{TanDEM-X_dem}
P.~Rizzoli, M.~Martone, C.~Gonzalez, C.~Wecklich, D.~{Borla Tridon}, B.~Bräutigam, M.~Bachmann, D.~Schulze, T.~Fritz, M.~Huber, B.~Wessel, G.~Krieger, M.~Zink, A.~Moreira, Generation and performance assessment of the global TanDEM-X digital elevation model, ISPRS J. Photogramm. Remote Sens. 132 (2017) 119--139.
https:\allowbreak{}/\allowbreak{}/\allowbreak{}doi.\allowbreak{}org/\allowbreak{}10.\allowbreak{}1016/\allowbreak{}j.\allowbreak{}isprsjprs.\allowbreak{}2017.\allowbreak{}08.\allowbreak{}008.

\bibitem{insar_dsm}
C.~Cao, Z.~Li, L.~Liu, M.~Jiang, Terrain-guided block adjustment for InSAR DSM elevation calibration, IEEE J. Sel. Top. Appl. Earth Obs. Remote Sens. 18 (2025) 12501--12510.
https:\allowbreak{}/\allowbreak{}/\allowbreak{}doi.\allowbreak{}org/\allowbreak{}10.\allowbreak{}1109/\allowbreak{}JSTARS.\allowbreak{}2025.\allowbreak{}3567263.

\bibitem{Liao_2013_TopographicMapping}
M.~Liao, H.~Jiang, Y.~Wang, T.~Wang, L.~Zhang, Improved topographic mapping through high-resolution SAR interferometry with atmospheric effect removal, ISPRS J. Photogramm. Remote Sens. 80 (2013) 72--79.
https:\allowbreak{}/\allowbreak{}/\allowbreak{}doi.\allowbreak{}org/\allowbreak{}10.\allowbreak{}1016/\allowbreak{}j.\allowbreak{}isprsjprs.\allowbreak{}2013.\allowbreak{}03.\allowbreak{}008.

\bibitem{insar_deformation_measurement}
A.~Parizzi, R.~Brcic, F.~De~Zan, InSAR performance for large-scale deformation measurement, IEEE Trans. Geosci. Remote Sens. 59~(10) (2021) 8510--8520.
https:\allowbreak{}/\allowbreak{}/\allowbreak{}doi.\allowbreak{}org/\allowbreak{}10.\allowbreak{}1109/\allowbreak{}TGRS.\allowbreak{}2020.\allowbreak{}3039006.

\bibitem{Raucoules_2007_Subsidence}
D.~Raucoules, C.~Colesanti, C.~Carnec, Use of SAR interferometry for detecting and assessing ground subsidence, C. R. Geosci. 339~(5) (2007) 289--302.
https:\allowbreak{}/\allowbreak{}/\allowbreak{}doi.\allowbreak{}org/\allowbreak{}10.\allowbreak{}1016/\allowbreak{}j.\allowbreak{}crte.\allowbreak{}2007.\allowbreak{}02.\allowbreak{}002.

\bibitem{Ng_2017_MiningSubsidence}
A.~H.-M. Ng, L.~Ge, Z.~Du, S.~Wang, C.~Ma, Satellite radar interferometry for monitoring subsidence induced by longwall mining activity using RADARSAT-2, Sentinel-1 and ALOS-2 data, Int. J. Appl. Earth Obs. Geoinf. 61 (2017) 92--103.
https:\allowbreak{}/\allowbreak{}/\allowbreak{}doi.\allowbreak{}org/\allowbreak{}10.\allowbreak{}1016/\allowbreak{}j.\allowbreak{}jag.\allowbreak{}2017.\allowbreak{}05.\allowbreak{}009.

\bibitem{Bovenga_2017_Landslide}
F.~Bovenga, G.~Pasquariello, R.~Pellicani, A.~Refice, G.~Spilotro, Landslide monitoring for risk mitigation by using corner reflector and satellite SAR interferometry: The large landslide of Carlantino (Italy), CATENA 151 (2017) 49--62.
https:\allowbreak{}/\allowbreak{}/\allowbreak{}doi.\allowbreak{}org/\allowbreak{}10.\allowbreak{}1016/\allowbreak{}j.\allowbreak{}catena.\allowbreak{}2016.\allowbreak{}12.\allowbreak{}006.

\bibitem{insar_earthquake}
D.~Cheloni, N.~A. Famiglietti, C.~Tolomei, R.~Caputo, A.~Vicari, The 8 September 2023, Mw 6.8, Morocco earthquake: A deep transpressive faulting along the active High Atlas mountain belt, Geophys. Res. Lett. 51~(2) (2024) e2023GL106992.
https:\allowbreak{}/\allowbreak{}/\allowbreak{}doi.\allowbreak{}org/\allowbreak{}10.\allowbreak{}1029/\allowbreak{}2023GL106992.

\bibitem{GF3}
Y.~Qin, Q.~Zhang, W.~Hong, B.~Han, F.~Li, J.~Shen, K.~Wang, M.~Wang, Gaofen-3 mission for InSAR time series analysis: A quantitative evaluation, IEEE J. Sel. Top. Appl. Earth Obs. Remote Sens. 18 (2025) 11428--11450.
https:\allowbreak{}/\allowbreak{}/\allowbreak{}doi.\allowbreak{}org/\allowbreak{}10.\allowbreak{}1109/\allowbreak{}JSTARS.\allowbreak{}2025.\allowbreak{}3552672.

\bibitem{LT1}
R.~Wang, K.~Liu, D.~Liu, N.~Ou, H.~Yue, Y.~Chen, W.~Yu, D.~Liang, Y.~Cai, LuTan-1: An innovative L-band spaceborne bistatic interferometric synthetic aperture radar mission, IEEE Geosci. Remote Sens. Mag. 13~(2) (2025) 58--78.
https:\allowbreak{}/\allowbreak{}/\allowbreak{}doi.\allowbreak{}org/\allowbreak{}10.\allowbreak{}1109/\allowbreak{}MGRS.\allowbreak{}2024.\allowbreak{}3478761.

\bibitem{Han_2025_Fucheng1}
Y.~Han, K.~Dai, J.~Deng, N.~Wen, W.~Ren, X.~Chen, J.~Du, H.~Wang, Fucheng-1, high-resolution Chinese interferometric SAR: First DInSAR result for landslides monitoring, Measurement 247 (2025) 116876.
https:\allowbreak{}/\allowbreak{}/\allowbreak{}doi.\allowbreak{}org/\allowbreak{}10.\allowbreak{}1016/\allowbreak{}j.\allowbreak{}measurement.\allowbreak{}2025.\allowbreak{}116876.

\bibitem{Wen_2026_Fucheng_Shenqi}
N.~Wen, K.~Dai, H.~Zhou, C.~Liu, W.~Ren, J.~Du, W.~Ran, Glacier velocity monitoring with domestic {Fucheng-1}/{Shenqi} {SAR} satellites and comparative analysis with {Sentinel-1} satellite missions, Natl. Remote Sens. Bull. 30~(4) (2026) 861--879.
https:\allowbreak{}/\allowbreak{}/\allowbreak{}doi.\allowbreak{}org/\allowbreak{}10.\allowbreak{}11834/\allowbreak{}jrs.\allowbreak{}20265385.

\bibitem{Zhang_InSAR_review_2025}
Q.~Zhang, H.~Fan, Y.~Qin, Y.~Zhou, Advances in interferometric synthetic aperture radar technology and systems and recent advances in Chinese SAR missions, Sensors 25~(15) (2025) 4616.
https:\allowbreak{}/\allowbreak{}/\allowbreak{}doi.\allowbreak{}org/\allowbreak{}10.\allowbreak{}3390/\allowbreak{}s25154616.

\bibitem{GEO_SAR_Review_hu}
C.~Hu, Z.~Chen, Y.~Li, X.~Dong, S.~Hobbs, Research progress on geosynchronous synthetic aperture radar, Fundam. Res. 1~(3) (2021) 346--363.
https:\allowbreak{}/\allowbreak{}/\allowbreak{}doi.\allowbreak{}org/\allowbreak{}10.\allowbreak{}1016/\allowbreak{}j.\allowbreak{}fmre.\allowbreak{}2021.\allowbreak{}04.\allowbreak{}008.

\bibitem{Li_GEOSAR_review_2025}
J.~Li, C.~Li, X.~Tan, D.~You, C.~Duan, S.~Zhang, H.~Dang, G.~Li, Q.~Zhang, A review of recent development of geosynchronous synthetic aperture radar technique, Remote Sens. 17~(20) (2025) 3405.
https:\allowbreak{}/\allowbreak{}/\allowbreak{}doi.\allowbreak{}org/\allowbreak{}10.\allowbreak{}3390/\allowbreak{}rs17203405.

\bibitem{Tomiyasu_geosar_1978}
K.~Tomiyasu, Synthetic aperture radar in geosynchronous orbit, in: New Mexico State Univ. Proc. of the 1978 Syn. Aperture Radar Technol. Conf., 1978.

\bibitem{Tomiyasu_geosar_1983}
K.~Tomiyasu, J.~L. Pacelli, Synthetic aperture radar imaging from an inclined geosynchronous orbit, IEEE Trans. Geosci. Remote Sens. GE-21~(3) (1983) 324--329.
https:\allowbreak{}/\allowbreak{}/\allowbreak{}doi.\allowbreak{}org/\allowbreak{}10.\allowbreak{}1109/\allowbreak{}TGRS.\allowbreak{}1983.\allowbreak{}350561.

\bibitem{Madsen_GEOInSAR_2001}
S.~Madsen, W.~Edelstein, L.~DiDomenico, J.~LaBrecque, A geosynchronous synthetic aperture radar; for tectonic mapping, disaster management and measurements of vegetation and soil moisture, in: IGARSS 2001. Scanning the Present and Resolving the Future. Proceedings. IEEE 2001 International Geoscience and Remote Sens. Symposium (Cat. No.01CH37217), Vol.~1, 2001, pp. 447--449.
https:\allowbreak{}/\allowbreak{}/\allowbreak{}doi.\allowbreak{}org/\allowbreak{}10.\allowbreak{}1109/\allowbreak{}IGARSS.\allowbreak{}2001.\allowbreak{}976185.

\bibitem{Madsen_GEOInSAR_2002}
S.~Madsen, C.~Chen, W.~Edelstein, Radar options for global earthquake monitoring, in: IEEE International Geoscience and Remote Sens. Symposium, Vol.~3, 2002, pp. 1483--1485.
https:\allowbreak{}/\allowbreak{}/\allowbreak{}doi.\allowbreak{}org/\allowbreak{}10.\allowbreak{}1109/\allowbreak{}IGARSS.\allowbreak{}2002.\allowbreak{}1026156.

\bibitem{GESS_2003}
{NASA}, {Jet Propulsion Laboratory}, Global earthquake satellite system: A 20-year plan to enable earthquake prediction, Tech. Rep. JPL 400-1069, Jet Propulsion Laboratory, California Institute of Technology, Pasadena, CA, USA (Mar. 2003).

\bibitem{MontiGuarnieri_GeoSTARe_2016}
A.~V. Monti-Guarnieri, A.~Recchia, F.~Rocca, O.~Bombaci, C.~Germani, A.~Broquetas, G.~Wadge, S.~Hobbs, et~al., Geosynchronous SAR for terrain \& atmosphere with short revisit (GeoSTARe), ESA SP (2016) 1--7.

\bibitem{geosar_water_cycle}
S.~E. Hobbs, A.~M. Guarnieri, A.~Broquetas, J.-C. Calvet, N.~Casagli, M.~Chini, R.~Ferretti, T.~Nagler, N.~Pierdicca, C.~Prudhomme, G.~Wadge, G-Class: geosynchronous radar for water cycle science – orbit selection and system design, J. Eng. 2019~(21) (2019) 7534--7537.
https:\allowbreak{}/\allowbreak{}/\allowbreak{}doi.\allowbreak{}org/\allowbreak{}10.\allowbreak{}1049/\allowbreak{}joe.\allowbreak{}2019.\allowbreak{}0601.

\bibitem{Hu_geosar_2013}
C.~Hu, Z.~Liu, T.~Long, An improved focusing method for geosynchronous SAR, Adv. Space Res. 51~(9) (2013) 1773--1783.
https:\allowbreak{}/\allowbreak{}/\allowbreak{}doi.\allowbreak{}org/\allowbreak{}10.\allowbreak{}1016/\allowbreak{}j.\allowbreak{}asr.\allowbreak{}2012.\allowbreak{}11.\allowbreak{}026.

\bibitem{Wu_BP_2023}
Y.~Wu, L.~Huang, B.~Zhang, X.~Wang, X.~Qi, An accurate and efficient BP algorithm based on precise slant range model and rapid range history construction method for GEO SAR, Remote Sens. 15~(21) (2023) 5191.
https:\allowbreak{}/\allowbreak{}/\allowbreak{}doi.\allowbreak{}org/\allowbreak{}10.\allowbreak{}3390/\allowbreak{}rs15215191.

\bibitem{Ding_image_2022}
Z.~Ding, K.~Zhu, T.~Zhang, L.~Li, Y.~Wang, G.~Wang, Y.~Gao, Y.~Wei, T.~Zeng, An autofocus back projection algorithm for GEO SAR based on minimum entropy, IEEE Trans. Geosci. Remote Sens. 60 (2022) 1--14.
https:\allowbreak{}/\allowbreak{}/\allowbreak{}doi.\allowbreak{}org/\allowbreak{}10.\allowbreak{}1109/\allowbreak{}TGRS.\allowbreak{}2022.\allowbreak{}3164922.

\bibitem{Ding_parameter_2016}
Z.~Ding, W.~Yin, T.~Zeng, T.~Long, Radar parameter design for geosynchronous SAR in squint mode and elliptical orbit, IEEE J. Sel. Top. Appl. Earth Obs. Remote Sens. 9~(6) (2016) 2720--2732.
https:\allowbreak{}/\allowbreak{}/\allowbreak{}doi.\allowbreak{}org/\allowbreak{}10.\allowbreak{}1109/\allowbreak{}JSTARS.\allowbreak{}2016.\allowbreak{}2570231.

\bibitem{Kou_orbit_2011}
L.-L. Kou, X.-Q. Wang, M.-S. Xiang, J.-S. Chong, M.-H. Zhu, Effect of orbital errors on the geosynchronous circular synthetic aperture radar imaging and interferometric processing, J. Zhejiang Univ. Sci. C 12~(5) (2011) 404--416.
https:\allowbreak{}/\allowbreak{}/\allowbreak{}doi.\allowbreak{}org/\allowbreak{}10.\allowbreak{}1631/\allowbreak{}jzus.\allowbreak{}C1000170.

\bibitem{Jiang_orbit_2015}
M.~Jiang, W.~Hu, C.~Ding, G.~Liu, The effects of orbital perturbation on geosynchronous synthetic aperture radar imaging, IEEE Geosci. Remote Sens. Lett. 12~(5) (2015) 1106--1110.
https:\allowbreak{}/\allowbreak{}/\allowbreak{}doi.\allowbreak{}org/\allowbreak{}10.\allowbreak{}1109/\allowbreak{}LGRS.\allowbreak{}2014.\allowbreak{}2385101.

\bibitem{Dong_orbit_2016}
X.~Dong, C.~Hu, T.~Long, Y.~Li, Numerical analysis of orbital perturbation effects on inclined geosynchronous SAR, Sensors 16~(9) (2016) 1420.
https:\allowbreak{}/\allowbreak{}/\allowbreak{}doi.\allowbreak{}org/\allowbreak{}10.\allowbreak{}3390/\allowbreak{}s16091420.

\bibitem{Hu_ionosphere_2016}
C.~Hu, Y.~Li, X.~Dong, C.~Cui, T.~Long, Impacts of temporal-spatial variant background ionosphere on repeat-track GEO D-InSAR system, Remote Sens. 8~(11) (2016) 916.
https:\allowbreak{}/\allowbreak{}/\allowbreak{}doi.\allowbreak{}org/\allowbreak{}10.\allowbreak{}3390/\allowbreak{}rs8110916.

\bibitem{Dong_troposphere_2019}
X.~Dong, J.~Hu, C.~Hu, T.~Long, Y.~Li, Y.~Tian, Modeling and quantitative analysis of tropospheric impact on inclined geosynchronous SAR imaging, Remote Sens. 11~(7) (2019) 803.
https:\allowbreak{}/\allowbreak{}/\allowbreak{}doi.\allowbreak{}org/\allowbreak{}10.\allowbreak{}3390/\allowbreak{}rs11070803.

\bibitem{Hu_geosar_insar_2015}
C.~Hu, Y.~Li, X.~Dong, T.~Long, Optimal data acquisition and height retrieval in repeat-track geosynchronous SAR interferometry, Remote Sens. 7~(10) (2015) 13367--13389.
https:\allowbreak{}/\allowbreak{}/\allowbreak{}doi.\allowbreak{}org/\allowbreak{}10.\allowbreak{}3390/\allowbreak{}rs71013367.

\bibitem{Hu_deformation_2017}
C.~Hu, Y.~Li, X.~Dong, R.~Wang, C.~Cui, B.~Zhang, Three-dimensional deformation retrieval in geosynchronous SAR by multiple-aperture interferometry processing: Theory and performance analysis, IEEE Trans. Geosci. Remote Sens. 55~(11) (2017) 6150--6169.
https:\allowbreak{}/\allowbreak{}/\allowbreak{}doi.\allowbreak{}org/\allowbreak{}10.\allowbreak{}1109/\allowbreak{}TGRS.\allowbreak{}2017.\allowbreak{}2721554.

\bibitem{Li_multibaseline_InSAR_2022}
Y.~Li, C.~Hu, D.~Ao, Rapid surface large-change monitoring by repeat-pass GEO SAR multibaseline interferometry, IEEE Geosci. Remote Sens. Lett. 19 (2022) 1--5.
https:\allowbreak{}/\allowbreak{}/\allowbreak{}doi.\allowbreak{}org/\allowbreak{}10.\allowbreak{}1109/\allowbreak{}LGRS.\allowbreak{}2020.\allowbreak{}3026326.

\bibitem{Zhang_LT4_2025}
Q.~Zhang, C.~Ni, C.~Dai, L.~Liu, Z.~Tang, W.~Shu, System design and key technologies of no.4 land exploration satellite 01, Chin. Space Sci. Technol. 45~(1) (2025) 1--11.
https:\allowbreak{}/\allowbreak{}/\allowbreak{}doi.\allowbreak{}org/\allowbreak{}10.\allowbreak{}16708/\allowbreak{}j.\allowbreak{}cnki.\allowbreak{}1000-\allowbreak{}758X.\allowbreak{}2025.\allowbreak{}0001.

\bibitem{CAST_LT4_service}
China Academy of Space Technology, LuTan-4 01 and the Ocean Salinity Satellite enter operational service (in Chinese), 5 February 2026. \url{https://www.cast.cn/news/8841}.

\bibitem{Liu_focusing_image_2025}
W.~Liu, H.~Li, J.~Zhang, G.-C. Sun, H.~Bian, J.~Xiang, M.~Xing, On the role of scene coordinate system in focusing of GEO SAR data with fast time-domain algorithm, IEEE J. Sel. Top. Appl. Earth Obs. Remote Sens. 18 (2025) 2355--2369.
https:\allowbreak{}/\allowbreak{}/\allowbreak{}doi.\allowbreak{}org/\allowbreak{}10.\allowbreak{}1109/\allowbreak{}JSTARS.\allowbreak{}2024.\allowbreak{}3517665.

\bibitem{Monti_2025}
M.~Monti, A.~Monti Guarnieri, F.~Pelliccia, A.~Renga, Geostationary interferometric SAR: Orbit design and control implementation, IEEE Trans. Geosci. Remote Sens. 63 (2025) 1--17.
https:\allowbreak{}/\allowbreak{}/\allowbreak{}doi.\allowbreak{}org/\allowbreak{}10.\allowbreak{}1109/\allowbreak{}TGRS.\allowbreak{}2025.\allowbreak{}3565889.

\bibitem{Chen_geometric_decorrelation_2022}
Z.~Chen, Y.~Li, C.~Li, Y.~Liu, X.~Dong, C.~Hu, Analysis of general geometric decorrelation in interferometric SAR, IEEE Geosci. Remote Sens. Lett. 19 (2022) 1--5.
https:\allowbreak{}/\allowbreak{}/\allowbreak{}doi.\allowbreak{}org/\allowbreak{}10.\allowbreak{}1109/\allowbreak{}LGRS.\allowbreak{}2022.\allowbreak{}3187070.

\bibitem{Sansosti_geometric_registration_2006}
E.~Sansosti, P.~Berardino, M.~Manunta, F.~Serafino, G.~Fornaro, Geometrical SAR image registration, IEEE Trans. Geosci. Remote Sens. 44~(10) (2006) 2861--2870.
https:\allowbreak{}/\allowbreak{}/\allowbreak{}doi.\allowbreak{}org/\allowbreak{}10.\allowbreak{}1109/\allowbreak{}TGRS.\allowbreak{}2006.\allowbreak{}875787.

\bibitem{Qin_coregistration_2018}
Y.~Qin, D.~Perissin, J.~Bai, Investigations on the coregistration of Sentinel-1 TOPS with the conventional cross-correlation technique, Remote Sens. 10~(9) (2018) 1405.
https:\allowbreak{}/\allowbreak{}/\allowbreak{}doi.\allowbreak{}org/\allowbreak{}10.\allowbreak{}3390/\allowbreak{}rs10091405.

\bibitem{Chen_bigdistortion_coregistration_2016}
Z.~Chen, L.~Zhang, G.~Zhang, An improved InSAR image co-registration method for pairs with relatively big distortions or large incoherent areas, Sensors 16~(9) (2016) 1519.
https:\allowbreak{}/\allowbreak{}/\allowbreak{}doi.\allowbreak{}org/\allowbreak{}10.\allowbreak{}3390/\allowbreak{}s16091519.

\bibitem{Zebker_1992}
H.~A. Zebker, J.~Villasenor, Decorrelation in interferometric radar echoes, IEEE Trans. Geosci. Remote Sens. 30~(5) (1992) 950--959.
https:\allowbreak{}/\allowbreak{}/\allowbreak{}doi.\allowbreak{}org/\allowbreak{}10.\allowbreak{}1109/\allowbreak{}36.\allowbreak{}175330.

\bibitem{Sheng_EarthCurvature_2011}
W.~Sheng, S.~E. Hobbs, Research on compensation of motion, Earth curvature and tropospheric delay in GEOSAR, Acta Astronaut. 68~(11) (2011) 2005--2011.
https:\allowbreak{}/\allowbreak{}/\allowbreak{}doi.\allowbreak{}org/\allowbreak{}10.\allowbreak{}1016/\allowbreak{}j.\allowbreak{}actaastro.\allowbreak{}2010.\allowbreak{}11.\allowbreak{}010.

\bibitem{Hensley_2005_UAVSAR}
S.~Hensley, K.~Wheeler, G.~Sadowy, T.~Miller, S.~Shaffer, R.~Muellerschoen, C.~Jones, H.~Zebker, S.~Madsen, P.~Rosen, Status of a {UAVSAR} designed for repeat pass interferometry for deformation measurements, in: 2005 IEEE MTT-S International Microwave Symposium Digest, 2005, pp. 1453--1456.
https:\allowbreak{}/\allowbreak{}/\allowbreak{}doi.\allowbreak{}org/\allowbreak{}10.\allowbreak{}1109/\allowbreak{}MWSYM.\allowbreak{}2005.\allowbreak{}1516963.

\bibitem{Bruno_2006}
D.~Bruno, S.~E. Hobbs, G.~Ottavianelli, Geosynchronous synthetic aperture radar: Concept design, properties and possible applications, Acta Astronaut. 59~(1) (2006) 149--156.
https:\allowbreak{}/\allowbreak{}/\allowbreak{}doi.\allowbreak{}org/\allowbreak{}10.\allowbreak{}1016/\allowbreak{}j.\allowbreak{}actaastro.\allowbreak{}2006.\allowbreak{}02.\allowbreak{}005.

\bibitem{Li_InSAR_Coreg_2012}
D.~Li, Y.~Zhang, A fast offset estimation approach for {InSAR} image subpixel registration, IEEE Geosci. Remote Sens. Lett. 9~(2) (2012) 267--271.
https:\allowbreak{}/\allowbreak{}/\allowbreak{}doi.\allowbreak{}org/\allowbreak{}10.\allowbreak{}1109/\allowbreak{}LGRS.\allowbreak{}2011.\allowbreak{}2166752.

\bibitem{Pallotta_Coreg_2020}
L.~Pallotta, G.~Giunta, C.~Clemente, Subpixel {SAR} image registration through parabolic interpolation of the 2-D cross correlation, IEEE Trans. Geosci. Remote Sens. 58~(6) (2020) 4132--4144.
https:\allowbreak{}/\allowbreak{}/\allowbreak{}doi.\allowbreak{}org/\allowbreak{}10.\allowbreak{}1109/\allowbreak{}TGRS.\allowbreak{}2019.\allowbreak{}2961245.

\bibitem{Fischler_RANSAC_1981}
M.~A. Fischler, R.~C. Bolles, Random sample consensus: A paradigm for model fitting with applications to image analysis and automated cartography, Commun. ACM 24~(6) (1981) 381--395.
https:\allowbreak{}/\allowbreak{}/\allowbreak{}doi.\allowbreak{}org/\allowbreak{}10.\allowbreak{}1145/\allowbreak{}358669.\allowbreak{}358692.

\bibitem{Ji_LT1_2023}
Y.~Ji, X.~Zhang, T.~Li, H.~Fan, Y.~Xu, P.~Li, Z.~Tian, Mining deformation monitoring based on LuTan-1 monostatic and bistatic data, Remote Sens. 15~(24) (2023) 5668.
https:\allowbreak{}/\allowbreak{}/\allowbreak{}doi.\allowbreak{}org/\allowbreak{}10.\allowbreak{}3390/\allowbreak{}rs15245668.

\bibitem{Hu_LT1_Datong_2024}
L.~Hu, X.~Tang, R.~Tom{\'a}s, T.~Li, X.~Zhang, Z.~Li, J.~Yao, J.~Lu, Monitoring surface deformation dynamics in the mining subsidence area using {LT-1} {InSAR} interferometry: A case study of Datong, China, Int. J. Appl. Earth Obs. Geoinf. 131 (2024) 103936.
https:\allowbreak{}/\allowbreak{}/\allowbreak{}doi.\allowbreak{}org/\allowbreak{}10.\allowbreak{}1016/\allowbreak{}j.\allowbreak{}jag.\allowbreak{}2024.\allowbreak{}103936.

\bibitem{Tang_FC1_Datong_2026}
G.~Tang, X.~Shi, K.~Dai, H.~Wang, P.~Dong, Q.~Wang, L.~Chen, W.~Ren, W.~Ran, H.~Yin, Surface subsidence monitoring and performance comparison of {Fucheng-1} {SAR} satellite in the {Datong} mining area, {Shanxi}, Natl. Remote Sens. Bull. 30~(4) (2026) 1182--1197.
https:\allowbreak{}/\allowbreak{}/\allowbreak{}doi.\allowbreak{}org/\allowbreak{}10.\allowbreak{}11834/\allowbreak{}jrs.\allowbreak{}20265389.

\bibitem{Xu_Datong_2022}
Y.~Xu, T.~Li, X.~Tang, X.~Zhang, H.~Fan, Y.~Wang, Research on the applicability of {DInSAR}, stacking-{InSAR} and {SBAS-InSAR} for mining region subsidence detection in the Datong coalfield, Remote Sens. 14~(14) (2022) 3314.
https:\allowbreak{}/\allowbreak{}/\allowbreak{}doi.\allowbreak{}org/\allowbreak{}10.\allowbreak{}3390/\allowbreak{}rs14143314.

\bibitem{Li_2025_LT4_SAR}
G.~Li, X.~Tan, C.~Li, S.~Nie, C.~Lin, Y.~Zhu, B.~Liu, The load design and implementation of {LT-4} space-borne {SAR}, Chin. Space Sci. Technol. 45~(4) (2025) 123--130.
https:\allowbreak{}/\allowbreak{}/\allowbreak{}doi.\allowbreak{}org/\allowbreak{}10.\allowbreak{}16708/\allowbreak{}j.\allowbreak{}cnki.\allowbreak{}1000-\allowbreak{}758X.\allowbreak{}2025.\allowbreak{}0064.

\bibitem{Wang_TLE_2009}
R.~Wang, J.~Liu, Q.~M. Zhang, Propagation errors analysis of TLE data, Adv. Space Res. 43~(7) (2009) 1065--1069.
https:\allowbreak{}/\allowbreak{}/\allowbreak{}doi.\allowbreak{}org/\allowbreak{}10.\allowbreak{}1016/\allowbreak{}j.\allowbreak{}asr.\allowbreak{}2008.\allowbreak{}11.\allowbreak{}017.

\bibitem{Xu_TLE_2019}
X.~Xu, Y.~Xiong, Study on orbit prediction error of space objects based on historical TLE, Acta Astron. Sin. 60~(4) (2019) 30.
https:\allowbreak{}/\allowbreak{}/\allowbreak{}doi.\allowbreak{}org/\allowbreak{}10.\allowbreak{}15940/\allowbreak{}j.\allowbreak{}cnki.\allowbreak{}0001-\allowbreak{}5245.\allowbreak{}2019.\allowbreak{}04.\allowbreak{}003.

\bibitem{Hallgarten_TLE_2025}
M.~I. Hallgarten La~Casta, D.~Amato, Debiasing of two-line element sets for batch least squares pseudo-orbit determination in MEO and GEO, Adv. Space Res. 75~(10) (2025) 7259--7289.
https:\allowbreak{}/\allowbreak{}/\allowbreak{}doi.\allowbreak{}org/\allowbreak{}10.\allowbreak{}1016/\allowbreak{}j.\allowbreak{}asr.\allowbreak{}2025.\allowbreak{}03.\allowbreak{}046.

\end{thebibliography}
\end{document}